\documentclass{aa}
\usepackage{graphics}
\usepackage{txfonts}
\usepackage{color}
\usepackage{xcolor}
\usepackage{subcaption}
\usepackage{ulem}
\begin{document} 
   \title{Gaia Data Release 4: AVU/BAM in the first 66 months of Gaia operations}
   \author{Alberto Riva\inst{1}
          \and
          Mario G. Lattanzi\inst{1}
          \and
          Mario Gai\inst{1}
          \and
          Ronald Drimmel\inst{1}
          \and
          Deborah Busonero\inst{1}
          \and
          Raffaella Buzzi\inst{1}
          \and
          Enrico Licata\inst{1}
          \and
          Lorenzo Bramante\inst{2}
          \and
          Rosario Messineo\inst{2}
          \and
          Luigi Squillante\inst{2}
          \and
          Roberto Morbidelli\inst{1}
          \and
          Maria Sarasso\inst{1}
          }
   \institute{INAF - Osservatorio Astrofisico di Torino,
              Strada Osservatorio, 20, I-10025, Pino Torinese (TO), 
Italy\\
              \email{alberto.riva@inaf.it}
         \and
         ALTEC s.p.a., Corso Marche, 74, I-10146, Torino (TO), Italy
             }

   \date{Received Month Day, 2026; accepted Month Day, 2026}

  \abstract
   {The Gaia payload is equipped with a Basic Angle Monitoring (BAM) device that, by means of laser metrology, 
produces two sets of interference fringes, each related to one of the two telescopes of the astrometric instrument. 
The movement of each fringe pattern is proportional to the angular variation of the Line-of-Sight (LOS) of each telescope.
This paper considers the operations of the BAM device as evaluated by the Astrometric Verification Unit (AVU/BAM) software system, a daily pipeline operated at the Italian Data Processing Center (DPCT), specifically devoted to independent monitoring of the Basic Angle Variation (BAV), one of the critical elements of the astrometric error budget.}
   {We discuss the AVU/BAM approach to the processing and analysis of the interferometric data from the BAM device.
The goal is the independent determination of the BA variations and their evolution with mission operations.}
   {We use a Fourier approach to extract the frequency information.
Here we focus on period and amplitude of the lowest frequency components, which account for most of the BAV fluctuations connected to the Gaia spin period.}
   {The BAM metrology results during intervals of regular science operations throughout the 66-month-period of data considered for fourth release of the Gaia data (DR4) are presented and discussed.}
   {This independent analysis of BAM data provides evidence of the robustness of the DPAC internal assessment of the Gaia astrometric error budget, representing a crucial contribution to the DR4 astrometric quality.
}
   \maketitle

\section{Introduction}
\label{s:introduction}

The Gaia Data Release 4 (DR4, \citet{DR4-DPACP-297}) is the fourth edition of the catalogue from the European Space Agency's Gaia mission (\citet{2016A&A...595A...1G}). 
It provides results built on the observations from the initial 66 months of nominal operations, started on July 2014 (\citet{2021A&A...649A...2L}). 
The DR4 performance is based on several key elements; in this paper, we address one of the fundamental instrument parameters, namely the Base Angle (BA), which must be monitored and calibrated throughout the mission. 

We summarize the measurement principle: the Gaia payload is composed of two nominally identical telescopes (hereafter, Astro1 and Astro2), both feeding the same focal plane.  
The two telescopes point to two Fields of View (FOVs) separated by an angle of about 106.5 degrees, called Basic Angle (BA). 
As the satellite spins with a period of approximately 6 hours (mean value: 6 hours and 75 seconds), corresponding to 4 complete revolutions per day, the BA lies on the plane orthogonal to the rotation axis, which evolves in object space by precession according to a given scanning law. 
Therefore, most stars are observed on the focal plane twice over about two hours, first through the preceding FOV (Astro1), then through the following FOV (Astro2).

The BA, in the Gaia concept, plays thus the role of a fundamental gauge, as parallax becomes observable by multiplexing on the same focal plane fields with sufficiently different parallax factors.
As a consequence, the BA is one of the critical components of the astrometric error budget, and should be made as stable as possible by design and through careful implementation. 
In fact, any unaccounted BA variation, or BAV, would have a direct impact on the astrometric performance, affecting the commensurability of the angular separation among pairs of objects, and, ultimately, the reconstruction of the whole celestial sphere, the core of the Gaia mission.
Therefore, it was recognized early on in the project that accurate real time knowledge of the BAV was a key asset for securing the mission success. 
This turned then into one of the most important science mission requirements, that led to the definition and realization of a dedicated laser metrology system for the Gaia astrometry: the Basic Angle Monitoring device, or BAM, the only instrument aboard Gaia capable of $\mu$as-level measurements (\citet{2000SPIE.4006..915S}, \citet{2014EAS....67...65M}; \citet{2014SPIE.9143E..0XM}, \citet{2014RMxAC..45...35R}, \citet{2016SPIE.9904E..2DM}, \citet{2016A&A...595A...2G}, \citet{2016A&A...595A...1G}, \citet{2018A&A...616A...1G}, \citet{2018A&A...616A...2L}, and \citet{2020arXiv201201533G}).
    
Different pipelines are dedicated to the analysis of the BAM Observations inside the Data Processing Analysis Consortium (DPAC), both on a daily and long-term time scale, with the aim of achieving an accurate daily knowledge of the BAV.
The AVU/BAM software system is one of the real time processing systems devoted to the calibration and analysis of the BAV measurements (see \cite{2018gdr2.reptE...2H}, Section 2.5), and it is included in the Astrometric Verification Unit (AVU) (see \citet{2016A&A...595A...1G} Section 7.1 and references therein).
AVU is an independent astrometric data reduction chain focused on those elements of the astrometric processing initially identified as crucial for the fulfillment of the final astrometric error budget.
It was implemented by DPAC, along with its own independent Data Processing Center (the DPCT, see below), for providing the Consortium with double-blind internal verification capabilities (besides the reference above, see also \cite{2018A&A...620A..40V} and references therein).
The AVU/BAM processing itself was used both for daily monitoring of the payload as well as for independent verification of the main pipeline; it has never been used with the AGIS astrometric processing (\cite{2021A&A...649A...2L}, see section 2.4 "Auxiliary Data") nor with the AVU-GSR pipeline.

The AVU/BAM software was integrated within the AVU infrastructure implemented at DPCT, the Italian Data Processing Center (one of a suite of six Gaia DPAC data processing and analysis centers), entirely dedicated to the operations of the AVU systems throughout Gaia's lifetime (\citet{2012SPIE.8451E..0EM}, \citet{2014SPIE.9150E..0KB}, \citet{2014RMxAC..45...35R}, \citet{2012SPIE.8451E..3CV}).
With reference to this article, DPCT continuously processed BAM raw measurement since Gaia's launch in 2013. 

This article reports on the results obtained from the AVU/BAM software system at DPCT on the BAM raw data, briefly anticipated in sec. 8.3 of \citet{2016A&A...595A...3F}. In particular, in sec. \ref{s:bamdata} below we give the essential description of the BAM raw data as received at DPCT from DPAC's Gaia Main Data Center. 
Results are presented and discussed in sec. \ref{s:results}, and sec. \ref{s:otherproperties}. 
Finally, conclusions and future developments are briefly addressed in sec. \ref{s:conclusions}.  
    
\section{Basic Angle Monitor Device}
\label{s:BamDevice}

   \begin{figure}
   \centering
    \includegraphics[width=9cm]{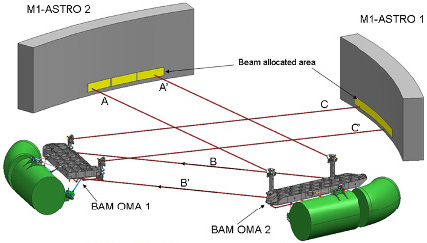}
      \caption{The BAM opto-mechanical layout overview. The BAM subsystems are supported by the SiC torus acting as a common optical bench for the whole payload.
              }
         \label{BamInstrument}
   \end{figure}

\begin{figure}
   \centering
    \includegraphics[width=9cm]{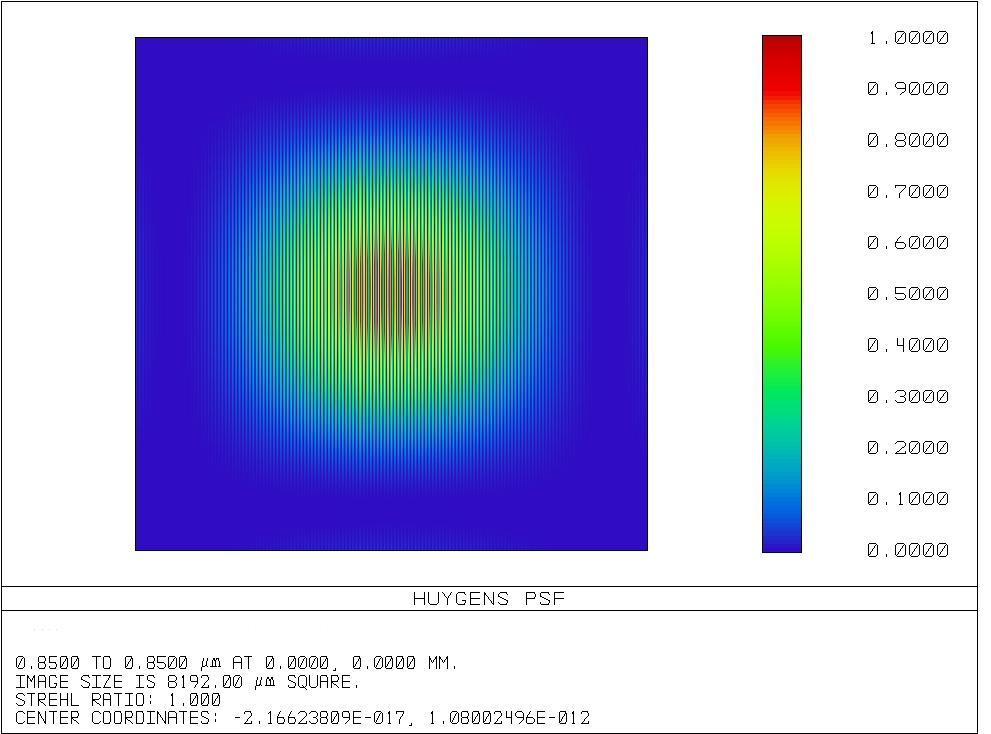}
      \caption{The nominal BAM interferogram (i.e. the Zemax simulation of the nominal configuration): the figure depicts the normalized noiseless intensity distribution expected on the focal plane.
              }
         \label{IdealFringe}
   \end{figure}

The BAM is based on a pair of laser interferometers feeding the two Gaia telescopes at the same time, thus monitoring variations of their Lines of Sight (LOS's, see Fig. \ref{BamInstrument}). 
Both interferometers are fed by a single diode laser source (850 $nm$), split into four beams with stable geometry and known phase relationship; the beams are distributed as a pair per telescope, each pair producing a set of fringes (similar to the far-field fringes achieved in Young's two-slit experiment) onto a dedicated CCD of the focal plane. 
The satellite primary mirrors are rectangular, with the associated PSF (Point Spread Function) featuring higher resolution in the direction of the primaries longer side.
Each pair of laser beams is separated by 540 $mm$ in the high resolution / along scan direction, generating a fringe pattern with a Young period comparable with the PSF (Figure \ref{IdealFringe}).
The telescope LOS position is encoded in the phase of the interferogram, so that the detector acts as the materialization of the measurement reference frame.
Perturbations of the opto-mechanical assembly within the whole telescope system induce changes in the relative phase of the laser beam pair resulting in variations of the intensity distribution of the fringe pattern (see Figure \ref{IdealFringe}), interpreted as photocenter displacements.\footnote{Such changes are strictly related to those affecting the wavefronts of stellar beams, imaged on the astrometric field (AF), modifying their image profile and therefore photo-centre locations (see \citet{2013PASP..125..444G}, and references therein).}

Given that the fringes are aligned with the Across Scan (AC) direction, it is assumed that 'movements', i.e. phase changes, of the Along Scan (AL) fringes are directly correlated with the component of the LOS movement that effectively contributes to a BAV.
An LOS displacement associated with a fringe pattern shift may be interpreted as an alignment change of the primary mirror, which produces the largest effect: sensitivity analysis evidences its stronger leverage compared to other optical components. 
However, it may be worth reminding that the BA is, in principle, a two-dimensional concept, in the sense that there is a BA for every position on the combined focal plane, due to the optical response of each telescope, matching that point to separate photon incoming directions.
However, a BAM measurement is referred to a specific focal plane position, corresponding to the location of the two interferograms, and therefore to the two conjugate directions in object space imaged by the two telescopes in that detector position. 
For the purpose of verification, the BA dependence across the focal plane can be considered as a second order effect taken care of by geometric calibration (\citet{2010SPIE.7731E..33B}, \citet{2018A&A...616A...2L}), and it will not be further discussed in this paper.
Therefore, in the following, the BA and its variation with time is regarded as a one-dimensional overall property of the Gaia instrument, representing the (along-scan) angular separation of the two LOS's.

\section{BAM Observations}
\label{s:bamdata}

The BAM device is based on a geometry similar to that of Young's interference experiment, in which the two slits are replaced by small laser beams with diameter $D$ = 9 $mm$, separated by a baseline $b$ = 0.54 $m$, generating a modulated signal on the focal plane, i.e., an interferogram, with $\sim$ 2.44 $b/D$ = 146 fringes, within the central lobe of the diffraction envelope of the individual (9 $mm$) aperture.
As described in \citet{2016A&A...595A...3F} (and references therein), the two telescopes are fed by separate beam pairs, generating similar interferometric spots on two separate windows of the same astrometric focal plane detector dedicated to BAM operations; the AL fringe period is $\lambda$ /$b$ = 325 $mas$, corresponding to 55 $\mu$$m$, i.e., 5.5 AL pixels (of 10 $\mu$$m$ each). 

\begin{figure*}
   \centering
    \includegraphics[width=18cm]{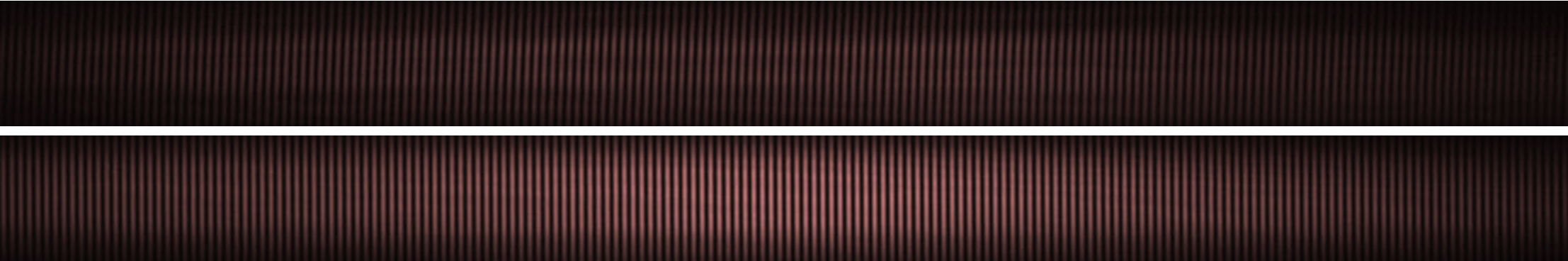}
      \caption{Typical layout of a BAM interferogram window belonging to LOS 1 (up) and LOS 2 (down). Note that, by design, the intensity is different due to the fact that laser beams have more reflections on one LOS than on the other (more folding mirrors). Note also that the LOS 1 fringes are slightly tilted (by design). More details in \citet{2014SPIE.9143E..0XM}.
              }
         \label{TypicalFringes}
   \end{figure*}

Each fringe acquisition window downlinked from the satellite has a format of 80 $\times$ 1000 samples (AC $\times$ AL). An AC sample is the binning of 4 AC pixels (of 30 $\mu$m each), while an AL sample is the same as 1 AL pixel (10 $\mu$m). 
The interferograms are integrated for $18.681~s$, and the two windows are read out in TDI mode at the same rate as the rest of the focal plane CCDs, and this takes $4.837~s$ (see Figure \ref{TypicalFringes}). 
Successive images of either fringe set, i.e. relative to LOS1 or LOS2, are then separated by the sampling period $P_{s}~= 23.518~s$, with a sampling frequency, $f_{s}$=$1/P{s}$, of about 42 $mHz$. 

The BAM raw windows are then delivered to the main Gaia Data Processing Center (DPC) at ESAC (DPCE, Madrid) and processed through the IDT pipeline (\citet{2016A&A...595A...3F}). 
Once IDT has  finished processing, data are sent to DPCT that starts its independent processing of the BAM raw images (\citet{2014RMxAC..45...35R}).  

\subsection{Coverage of Gaia's first 66 months science operations and Satellite Events}
\label{ss:DR2periodcoverage}

The period of Gaia's science data covered by DR4 spans from OBMT\footnote{OBMT = On-Board Mission Time; this is the time provided by the clock aboard Gaia and is recorded in nano-seconds.} 1078.3795 Rev (the OBMT given in units of satellite revolutions, Rev) or J2014.5624599~TCB (2014~July~25, 10:30:00~UTC; TCB=Barycentric Coordinate Time) to OBMT 9100.2963~Rev, or J2020.0531628~TCB (2020~Jan~20, 22:00:00~UTC), for a total amount of about 66 months. 

Within this interval, several events occurred that affected the quality of the astronomical instrument and BAM data.
In particular, at approximately Rev 1316, Rev 2330, and Rev 4112, payload decontaminations were performed (\citet{2016A&A...595A...2G}), while at approximately Rev 5263, and Rev 6293 the satellite entered into Safe Mode. 
The BAM instrument reacts to the large thermal stress induced on the payload during these decontaminations and safe modes events by showing correspondingly large oscillations in flux and fringe location displacements, leading to large discontinuities in the fringe measurement series.
It is worth mentioning here that, once the satellites settles back into science operation mode, the fringe pattern can be significantly different from the previous one, possibly requiring a re-centering of the readout window (see below).

Table \ref{table:DR2Events} and Table \ref{table:DR2VPU} summarize the most important events occurring during the DR4 interval.
They are complementary and are split only for convenience.
Note that the first event (a Safe Mode) occurred 8 days before the start of science operations, but its thermal settling required much longer than that, thus affecting the period of interest. 

\begin{table*}
\caption{{Description of the main events occurred in DR4 interval.}}             
\label{table:DR2Events}      
\small\centering                          
\begin{tabular}{c c c c c c}        
\hline\hline                 
Date & Event start & Event end & Event & Notes & Acronyms \\  
$[dd mm yy]$ & $[Rev]$ & $[Rev]$ & & & \\
\hline                        
17 07 14 & 1047.742 & 1066.329 & Safe Mode & Before Operations & \\
21 08 14 & 1185.163 & 1189.302 & SKM \#10 & 4 sub-events & Station Keeping Manoeuvre \\
09 09 14 & 1261.364 & 1261.559 & SKM \#11 & & \\
22 09 14 & 1316.492 & 1324.101 & Decontamination & 7.609 Revs & \\
25 09 14 & 1325.520 & 1326.580 & GareQ event & Scan Law change & \\
09 10 14 & 1380.717 & 1380.928 & SKM \#12 & & \\
24 10 14 & 1443.950 & 1443.975 & Refocus & & \\
07 11 14 & 1498.051 & 1498.296 & SKM \#13 & & \\
04 12 14 & 1606.506 & 1606.727 & SKM \#14 & & \\
15 12 14 & 1651.202 & 1651.835 & PDHU switch off & & Payload Data Handling Unit  \\
14 01 15 & 1770.015 & 1770.246 & SKM \#15 & & \\
05 04 15 & 2094.005 & 2095.569 & PDHU switch off & & \\
06 04 15 & 2099.225 & 2099.453 & SKM \#16 & & \\
29 04 15 & 2192.256 & 2195.218 & PDHU switch off & about 17hrs 45mins & \\
13 05 15 & 2246.649 & 2246.868 & SKM \#17 & VPU sofware patch & Video Processing Unit \\
03 06 15 & 2330.617 & 2338.962 & Decontamination & 8.345 Revs & \\
15 07 15 & 2499.494 & 2499.711 & SKM \#18 & & \\
03 08 15 & 2574.644 & 2574.728 & Refocus & Telescope 1 & \\
16 09 15 & 2751.342 & 2751.570 & SKM \#19 & & \\
29 10 15 & 2922.121 & 2923.067 & STR switch off & STR-1 & Star TRacker  \\
06 11 15 & 2954.029 & 2955.742 & Moon eclipse & (5\% Occultation) & \\
22 11 15 & 3018.714 & 3018.714 & Re-centering of BAM window & only FOV2 & \\
29 11 15 & 3045.133 & 3048.185 & PDHU switch off & about 18.5hrs & \\
20 01 16 & 3254.088 & 3254.326 & SKM \#20 & & \\
01 04 16 & 3542.115 & 3542.340 & SKM \#21 & & \\
27 04 16 & 3646.726 & 3647.930 & Moon eclipse & (6\% occultation) & \\
16 04 16 & 3603.253 & 3605.257 & MPS anomaly & Electrostatic discharge &  \\
01 05 16 & 3663.442 & 3665.188 & Moon eclipse & (5\% occultation) & \\
26 07 16 & 4006.207 & 4006.215 & PDHU interruption & & \\
27 07 16 & 4009.662 & 4009.889 & SKM \#22 & & \\
12 08 16 & 4074.779 & 4076.063 & PDHU reset & & \\
22 08 16 & 4112.292 & 4121.292 & Decontamination & 9 Revs & \\
28 09 16 & 4263.520 & 4263.750 & SKM \#23 & & \\
01 11 16 & 4399.058 & 4399.273 & SKM \#24 && \\
28 12 16 & 4626.858 & 4627.094 & SKM \#25 & & \\
08 02 17 & 4795.374 & 4795.842 & GareQ event & Spin phase update & \\
20 04 17 & 5078.547 & 5078.859 & SKM \#26 & & \\
05 06 17 & 5263.753 & 5271.822 & Spacecraft Safe Mode & about 8 Revs & \\
14 06 17 & 5298.332 & 5298.546 & SKM \#27 & & \\
11 07 17 & 5406.215 & 5406.283 & Refocus & Both Telescopes & \\
03 08 17 & 5497.993 & 5498.233 & SKM \#28 & & \\
19 10 17 & 5807.043 & 5807.296 & SKM \#29 & & \\
24 01 18 & 6195.438 & 6195.658 & SKM \#30 & & \\
18 02 18 & 6293.367 & 6335.171 & Spacecraft Safe Mode & about 42 Revs & \\
07 03 18 & 6363.048 & 6363.282 & SKM \#31 & & \\
25 04 18 & 6558.667 & 6558.879 & SKM \#32 & & \\
03 05 18 & 6591.136 & 6591.444 & Moon eclipse & (2\% occultation) & \\
18 07 18 & 6893.848 & 6894.061 & SKM \#33 & & \\
19 09 18 & 7145.693 & 7145.909 & SKM \#34 & & \\
24 10 18 & 7286.099 & 7286.331 & SKM \#35 & & \\
02 12 18 & 7447.699 & 7447.784 & Refocus & Both Telescopes & \\
19 12 18 & 7510.891 & 7511.117 & SKM \#36 & & \\
25 01 19 & 7659.588 & 7659.606 & PDHU Switch off & & \\
27 02 19 & 7789.864 & 7790.101 & SKM \#37 & & \\
07 03 19 & 7820.869 & 7820.887 & PDHU Switch off & & \\
03 04 19 & 7930.814 & 7930.854 & PDHU Switch off & & \\ 
24 04 19 & 8014.638 & 8014.872 & SKM \#38 & & \\
16 07 19 & 8345.814 & 8348.511 & NSL Reverse precession & & Nominal Scanning Law \\
26 07 19 & 8387.374 & 8387.597 & SKM \#39 & WEAM touch up & Whitehead Eclipse Avoidance Manoeuvre \\ 
24 09 19 & 8627.844 & 8628.113 & SKM \#40 & & \\
03 12 19 & 8907.284 & 8907.510 & SKM \#41 & & \\
\hline
\end{tabular}
\end{table*}

\begin{table*}
\caption{{Description of the main Video Processing Unit (VPU, 7 units) resets occurred during the 66 months of DR4. This table is complementary to Table \ref{table:DR2Events}. Note that after patch 2.8.1, the VPU reset issue was directly solved onboard.}}             
\label{table:DR2VPU}      
\centering                          
\begin{tabular}{c c c c c}        
\hline\hline                 
Date & Event start & Event end & Event & Notes \\  
$[ddmmyy]$ & $[Rev]$ & $[Rev]$ & & \\
\hline                        
27 07 14 & 1088.127 & 1090.195 & VPU reset & VPU7 \\
29 08 14 & 1220.421 & 1220.739 & VPU reset & VPU4 \\
24 09 14 & 1324.599 & 1328.055 & VPU reset & VPU5 \\
28 09 14 & 1336.677 & 1336.819 & VPU reset & VPU2 \\
29 09 14 & 1343.873 & 1347.991 & VPU reset & VPU7 \\
04 10 14 & 1362.233 & 1363.930 & VPU reset & VPU5 \\
14 10 14 & 1401.999 & 1402.116 & VPU reset & VPU5 \\
15 10 14 & 1407.346 & 1407.943 & VPU reset & VPU1 \\
16 10 14 & 1409.056 & 1410.010 & VPU reset & VPU6 \\
16 10 14 & 1412.008 & 1413.650 & VPU reset & VPU7 \\
17 10 14 & 1414.056 & 1415.063 & VPU reset & VPU4 \\
20 10 14 & 1427.963 & 1427.993 & VPU reset & VPU5 \\
20 10 14 & 1428.346 & 1428.438 & VPU reset & VPU6 \\
23 11 14 & 1562.652 & 1563.955 & VPU reset & VPU6 \\
24 11 14 & 1566.919 & 1567.136 & VPU reset & VPU6 \\
26 11 14 & 1574.453 & 1575.095 & VPU reset & VPU7 \\
29 11 14 & 1585.017 & 1585.144 & VPU reset & VPU6 \\
02 12 14 & 1598.579 & 1599.102 & VPU reset & VPU5 \\
10 12 14 & 1632.305 & 1632.345 & VPU reset & VPU7 \\
15 12 14 & 1652.337 & 1652.479 & VPU reset & VPU7 \\
15 01 15 & 1773.709 & 1774.727 & VPU reset & VPU5 \\
19 01 15 & 1791.450 & 1791.497 & VPU reset & VPU6 \\
23 01 15 & 1806.709 & 1807.872 & VPU reset & VPU6 \\
19 02 15 & 1915.111 & 1915.283 & Load SW v2.7.4 & VPU5 \\
20 02 15 & 1919.018 & 1919.160 & VPU reset & VPU5 \\
26 02 15 & 1943.453 & 1943.589 & VPU reset & VPU4 \\
28 02 15 & 1951.240 & 1951.496 & VPU reset & VPU5 \\
03 03 15 & 1962.369 & 1962.508 & VPU reset & VPU5 \\
21 03 15 & 2033.147 & 2034.908 & VPU reset & VPU4 \\
26 03 15 & 2054.816 & 2055.213 & Load SW v2.7.5 & VPU4-6-7 \\
01 04 15 & 2079.197 & 2079.505 & VPU reset & VPU5 \\
07 04 15 & 2102.773 & 2103.458 & Load SW v2.8 & VPU5 \\
16 04 15 & 2137.206 & 2139.558 & 2 x VPU reset & VPU4 \\
17 04 15 & 2142.287 & 2142.574 & 2 x VPU reset & VPU7 \\
18 04 15 & 2147.093 & 2147.185 & VPU reset & VPU6 \\
19 04 15 & 2150.430 & 2150.671 & VPU reset & VPU4 \\
20 04 15 & 2154.119 & 2154.254 & VPU reset & VPU7 \\
20 04 15 & 2154.434 & 2154.610 & VPU reset & VPU6 \\
23 04 15 & 2167.328 & 2167.394 & VPU reset & VPU6 \\
24 04 15 & 2170.676 & 2186.379 & Load SW v2.8.1 & All VPU \\
\hline
\end{tabular}
\end{table*}

\section{AVU/BAM data analysis}
\label{s:dataanalysis}

During Gaia's Commissioning phase, a dominant $\sim$6-hour period "modulation" (46 $\mu$Hz) of the LOS was observed with amplitude of order of 1 $m$as, i.e. more than two orders of magnitude larger than the initial specification (4 $\mu$as systematic) from mission requirements (\citet{2016A&A...595A...1G}), making the BAM measurements a crucial input to the astrometric processing.

\begin{figure}
   \centering
    \includegraphics[width=4cm]{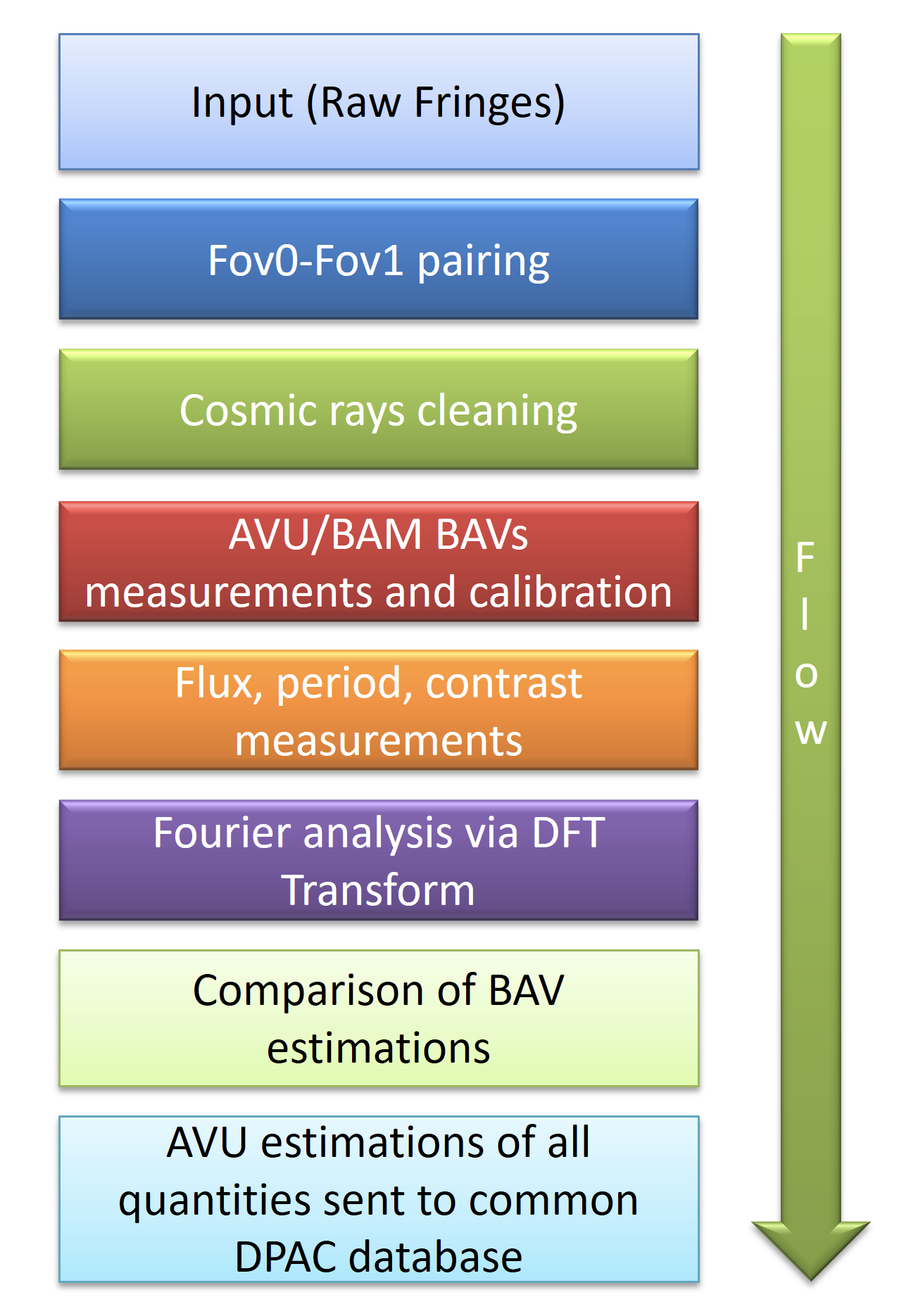}
      \caption{The AVU/BAM flow diagram with the main processing steps summarizing the software functionalities implemented for the analysis of the BAM measurements within the DR4 timeframe. 
              }
         \label{Bamblocks}
   \end{figure}

Therefore, the AVU/BAM system was immediately called into daily operations to monitor the BAM fringe measurements (\citet{2016A&A...595A...3F}).
The AVU/BAM operational implementation at DPCT is dedicated to both daily (24hr) monitoring, i.e. day-to-day processing of metrology data of about four satellite revolutions, and the long-term analysis, as presented in this paper, done with the AVU/BAM cyclic pipeline.
Figure \ref{Bamblocks} shows a schematic view of the AVU/BAM main data reduction process summarizing the software functionalities implemented for the analysis of the DR4 BAM data.

\subsection{AVU/BAM measurements of raw fringe images}
\label{ss:measurements}

The BAM interferograms provide a time series of phase measurements that appears ideal for Fourier analysis, with the Nyquist limit at half the sampling frequency $f_{Ny}$=$0.5~f_{s}$~$\simeq$ 21.3 $mHz$.  

A simple mathematical representation of an ideal, one-dimensional BAM interferogram $E(x)$ is given by: 

\begin{equation}
  \label{eq:Fringe}
  E(x) = {A e^{-\frac{(x-\mu)^2}{2\sigma^2}} } * {sin \left( \frac{2\pi x}{FP} + \alpha \right) }, 
\end{equation}
where, $x$ is the spatial coordinate, $A$, $\mu$ and $\sigma$ are, respectively, amplitude, mean and width of the gaussian shape representing the (single beam) aperture diffraction envelope; then, two more parameters, fringe period ($FP$) and fringe phase ($\alpha$), fully define the interference pattern. 
A Gaussian function for the diffraction envelope, in place of the usual Bessel's representation, is more appropriate here for, because of a known defocus found at the level of the laser source (\citet{2014EAS....67...65M}; \citet{2014SPIE.9143E..0XM}, \citet{2016A&A...595A...3F}).
Notice that, Equation \ref{eq:Fringe} only serves the purpose of illustrating the meaning of the quantities the AVU/BAM pipeline derives from each BAM interferogram; it is not actually used to fit the images.
The actual signal has a more complex structure, with non negligible phase variation over the fringe pattern and structured envelope, due to optical aberrations and other system contributions.
This fact made ad-hoc algorithms necessary in order to estimate the BA Variations (BAVs).
To that purpose, we developed several specific modules to process the BAM fringes and calculate the critical quantities. 
In this paper we concentrate on the analysis of the results from the Raw Data Processing Algorithm (RDP).
The RDP algorithm relies on cross-correlating BAM observations with a template empirically built from a set of observed fringes in a given time interval.
Mathematical details and statistical properties on our template construction and location estimations can be found in \cite{2013PASP..125.1383G}, and \citet{2014RMxAC..45...35R}.

Before the actual BAV estimations, AVU/BAM software operates a cleaning of cosmic rays on the fringe pattern.
The cleaning principle relies on across scan continuity of fringe features: the AC profile of the BAM images is not modulated (see Figures \ref{IdealFringe} and \ref{TypicalFringes}), and carry basically the profile information of the envelope. 
We remark that the vast majority of raw images are affected by spot artifacts, most likely induced by charged particles hitting the focal plane. 
The AC profile of the pixel column affected by a cosmic particle appears like a "hill with a spike".
The basic idea of cleaning is "cut" the spike and leave the hill.
Such a simple algorithm cleans the large majority of cosmic rays coming from random directions, that induce spurious image features similar to dots or lines with random orientations.
Instead, it is insensitive to cosmic ray effects appearing as near-vertical lines, and these are not easily distinguishable from actual fringes. 
Those BAM images not suitable to this simple cleaning account for less than 1\% of the total during normal science operating conditions; they are simply discarded in the daily processing for efficiency reasons.
More complex algorithms may be devised for future implementation, e.g. reprocessing aimed at further improving mission accuracy.

\begin{figure}
   \centering
   \begin{subfigure}{0.4\textwidth}
    \includegraphics[width=8cm]{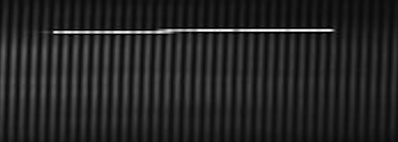}
   \end{subfigure}
   \begin{subfigure}{0.4\textwidth}
    \includegraphics[width=8cm]{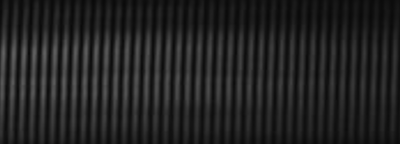}
   \end{subfigure}
      \caption{Zoom of the LOS1 fringe pattern with a cosmic ray trace (top panel), and its restoration after the cleaning procedure (bottom panel).}
         \label{fig:outlierremoval}
\end{figure}

Figure \ref{fig:outlierremoval} shows a typical scenario: a BAM frame with a cosmic ray that leaves a near-horizontal trace on the fringe pattern (top panel), and the same frame after the cleaning procedure (bottom panel).
The cosmetic quality of the fringe pattern is clearly restored; the astrometric information is slightly degraded, as the pixels affected by the cosmic ray event lost their information content, but the data processing remains functional. 
As expected, the temporary noise increase depends on the size of the image damaged region.

The pipeline uses a non-parametric cross-correlation technique to measure all of the fringe quantities in Eq. \ref{eq:Fringe} (\cite{2013PASP..125.1383G} and references therein), but here we concentrate on the fringe phase measurements, carrying the high spatial resolution information of the fringe packet location at the given time.   
Each LOS produces a fringe set and the variation of their location with time is equivalent to an overall LOS change in the AL direction (see sec. \ref{s:BamDevice}).
Taking the difference of the two LOS directions at the same time provides an effective BAV measurement.

The RDP (Raw Data Processing) part of the AVU/BAM code is focused on measuring the fringe movement in the AL direction of each LOS. 
After binning each interferogram in the AC direction (to maximize signal-to-noise), a 1D cross-correlation procedure is used to estimate the phase difference (displacement) of the fringe pattern in each frame relative to the position of a reference pattern (one for each LOS), or template ($T$), obtained as the median fringe after stacking all of the BAM images over a complete revolution (i.e. $\sim$ 922 images in 6 hours).

We developed a detailed signal simulation and analysis package that provides statistical estimators like average error (AVE), normalized average error (NAE) and normalized standard deviation (NSD). 
Using these simulated fringes we verified that each parameter estimated by each BAM software module has its own sensitivity to noise, and therefore required a specific analysis.
The BAM observations, used as the starting point for all subsequent computations, are basically an image of interference fringes, and all the parameters that contribute to the creation of such an image are, in principle, affected by some kind of noise: Poissonian noise affecting pixel values and consequently signal amplitude or gaussian noise affecting period, phase or tilt.
To estimate the formal errors for each of these quantities we started from the uncertainties, or measurement errors, affecting the source data (where available) and used standard techniques of propagation of uncertainty. 
When model information is not sufficiently detailed, reliable, or easily manageable by analytical methods, we derive the uncertainty with numerical techniques (\cite{2013PASP..125.1383G}).

\subsection{BAV Fourier Analysis}
\label{ss:philosophyforfourieranalysis}

To characterize the RDP BAV measurement series, we utilized Fourier analysis.
The following functional form was used to reconstruct the time series after our DFT (Discrete Fourier Transform) processing:

\begin{equation}
  \label{eq:fourierbav}
  BAV ($t$)= (m$t$^2+n$t$+q) + \sum_{i=0}^{3} A_i sin (\omega_i $t$+\phi_i),
\end{equation}
where $t$ is the time (in OBMT), $m$, $n$, and $q$ are the coefficients of the quadratic detrending estimated using the least-squares analysis of the initial measurements; $A_i$, $\omega_i$, $\phi_i$ are amplitude, frequency and phase of the sinusoidal components, respectively.
For each dataset we apply a Fourier Transform after detrending, and we focus on the main peaks, analyzing their properties.
This approach quantifies the presence of a few significant amplitude harmonics in addition to the well known fundamental $\sim$6-hr period.
As described in section \ref{s:results}, the signal model is conveniently and sufficiently described by the first four frequency components ($i$=0,1,2,3), i.e. the fundamental and its lowest three harmonics.

We analyze the full 66 months covered by DR4 with a time window of 10 revolutions (abbreviated to Revs), corresponding to 60 hours or 2.5 days.
The 10 Rev data sets are analyzed independently in steps of 2 revolutions.

\subsection{Treatment of the outliers}
\label{ss:IDT}

Large outliers, i.e. BAV measurements above and below a 3 $mas$ threshold relative to the main BAM $\sim$6-h modulation, were removed before application of our time series analyses.
In proximity of events like decontaminations, this kind of filtering is not reliable, since the system is affected by large perturbations, and the algorithm is expected to respond in a non-nominal way.

\section{Results and discussion}
\label{s:results}

In this section we focus mainly on the two most relevant parameters: period and amplitude of the BAV modulation.
A simple interpretation of the phenomenon explains it as a residual thermal effect, fed by the approximately constant Sun irradiation, associated with a non uniform coupling between service module and payload of the spinning satellite, in spite of shielding and insulation (\citet{2016A&A...595A...3F}).
The first finding of the analysis is that the most significant contribution to BAV is limited to the first 4 Fourier components (i.e. $i$=0,1,2,3), which led us to use Eq. \ref{eq:fourierbav}.
Indeed all DFT peaks above $i$=3 have comparable magnitude, and are not easily distinguished from pure noise.

\subsection{BAV Period}
\label{s:bavperiod}

\begin{figure}
   \centering
   \begin{subfigure}{0.4\textwidth}
    \includegraphics[width=7.5cm]{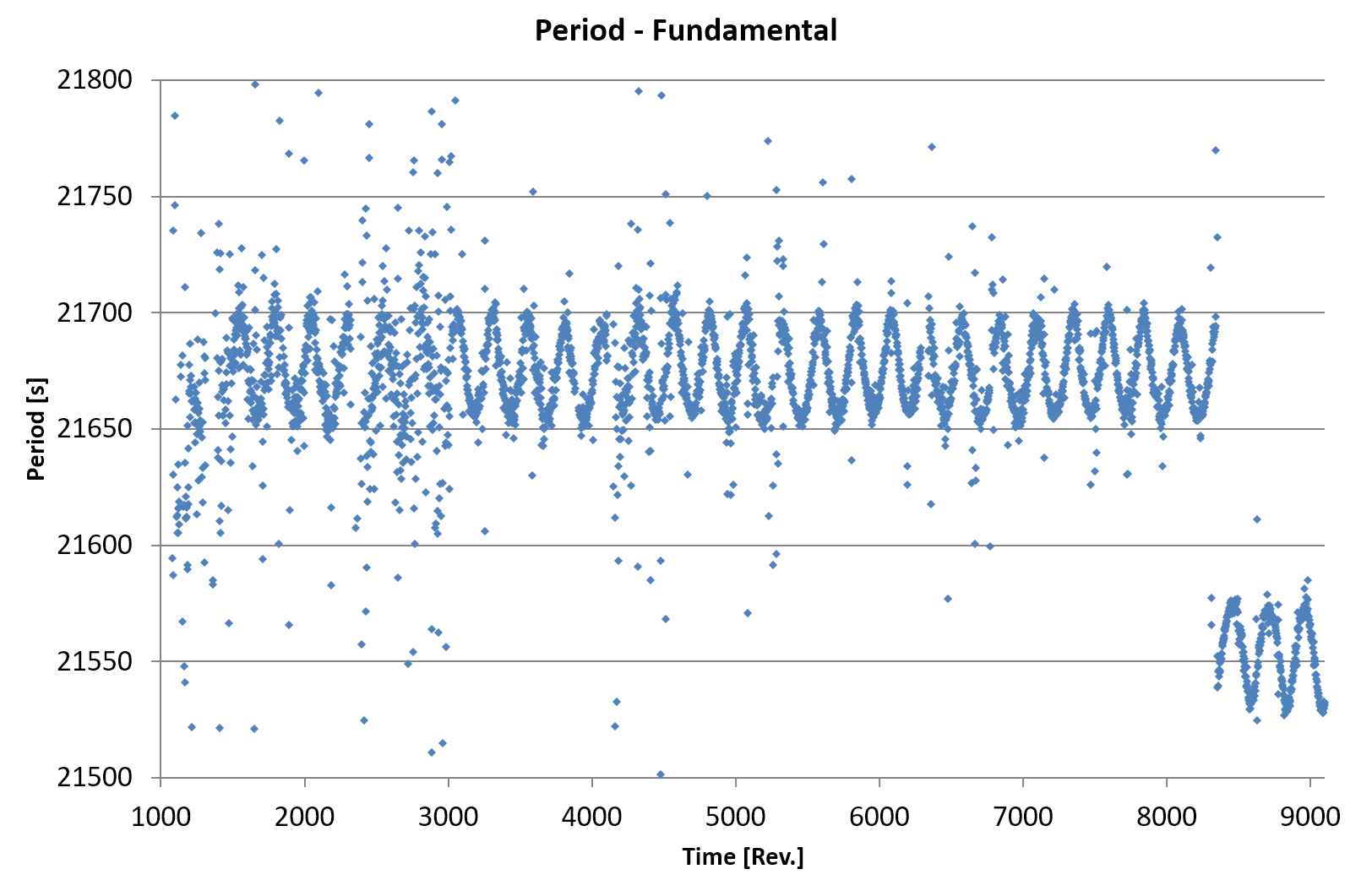}
   \end{subfigure}
   \begin{subfigure}{0.4\textwidth}
    \includegraphics[width=7.5cm]{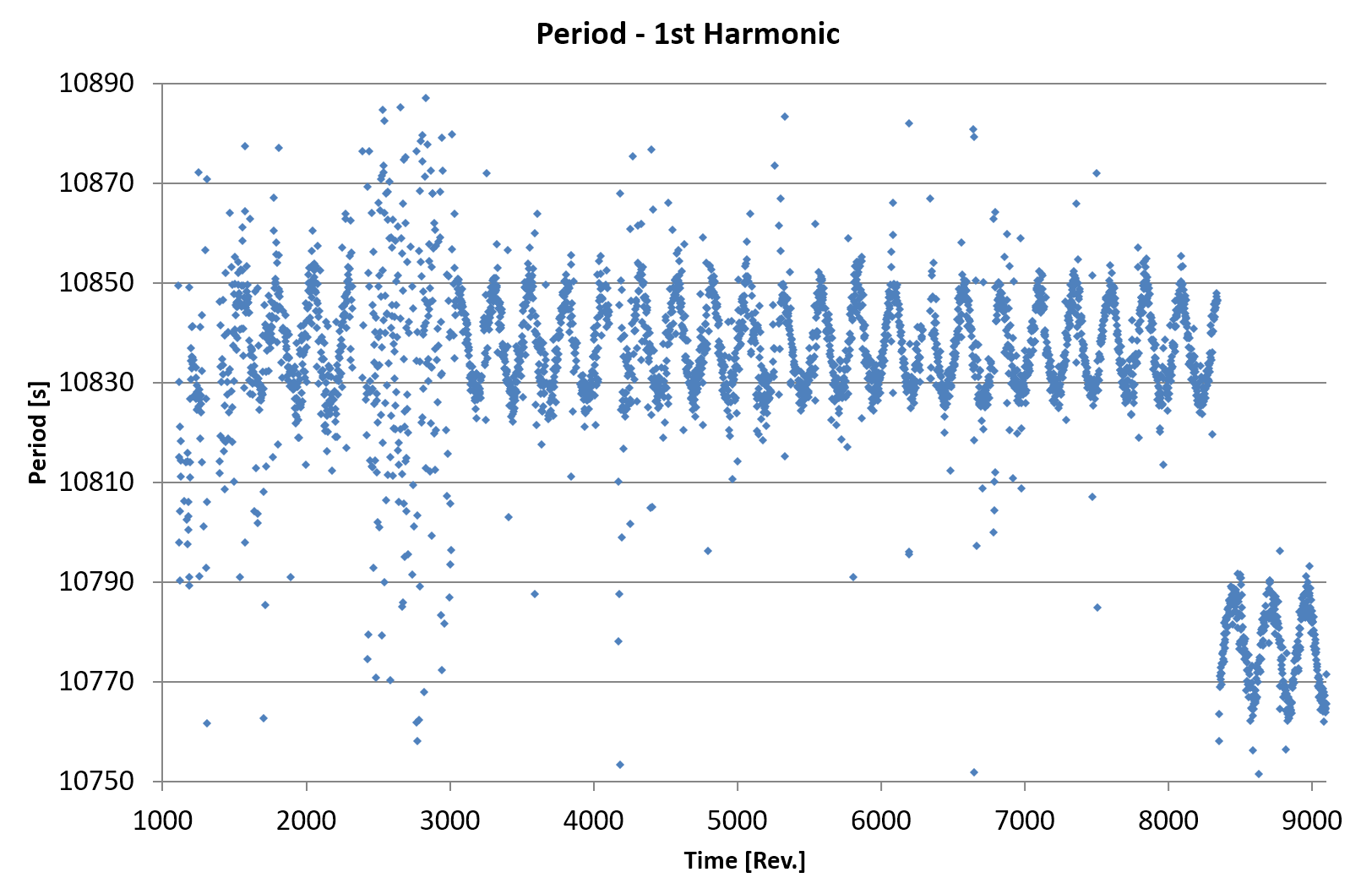}
   \end{subfigure}
   \begin{subfigure}{0.4\textwidth}  
    \includegraphics[width=7.5cm]{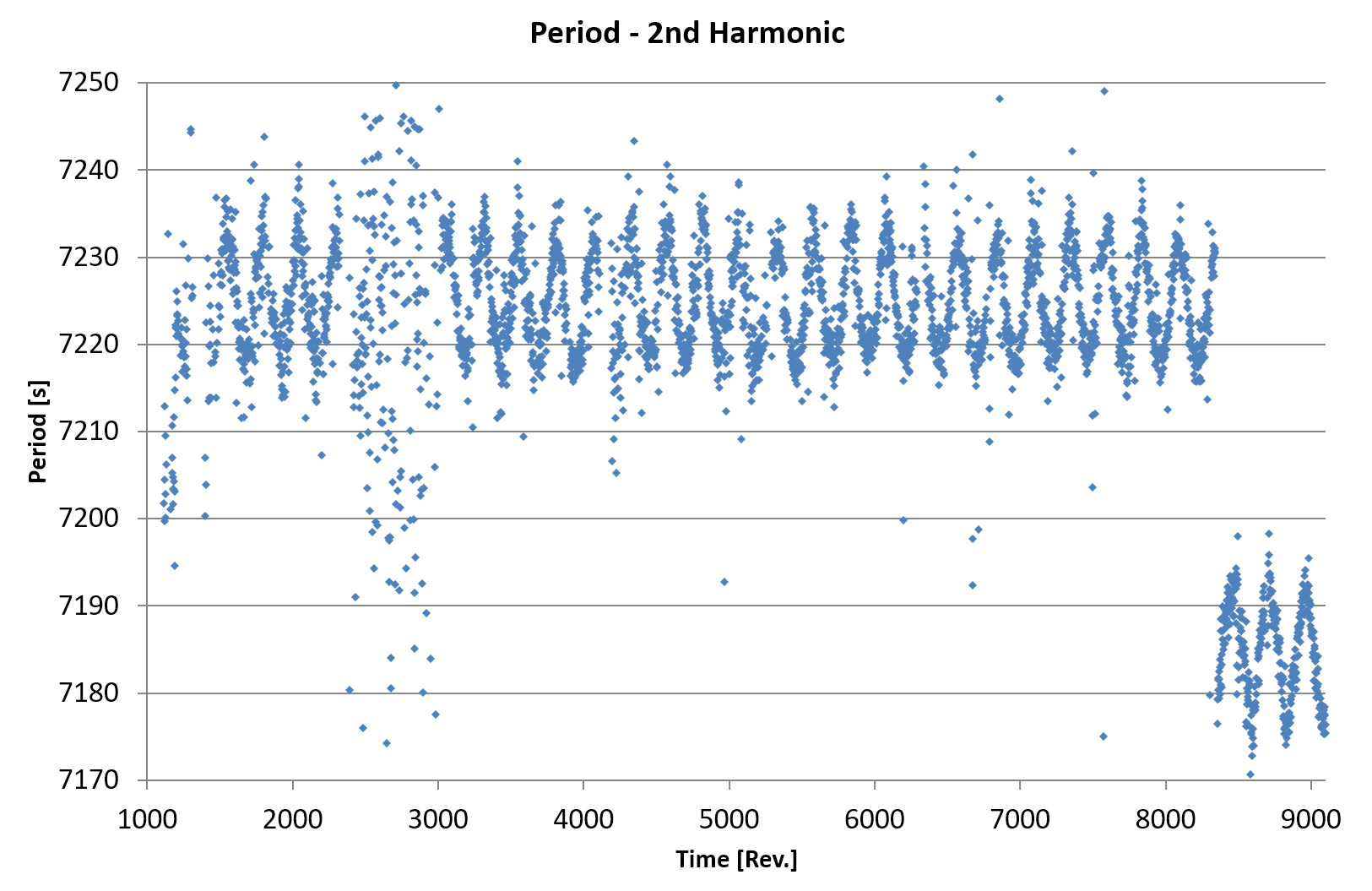}
   \end{subfigure}
   \begin{subfigure}{0.4\textwidth}
    \includegraphics[width=7.5cm]{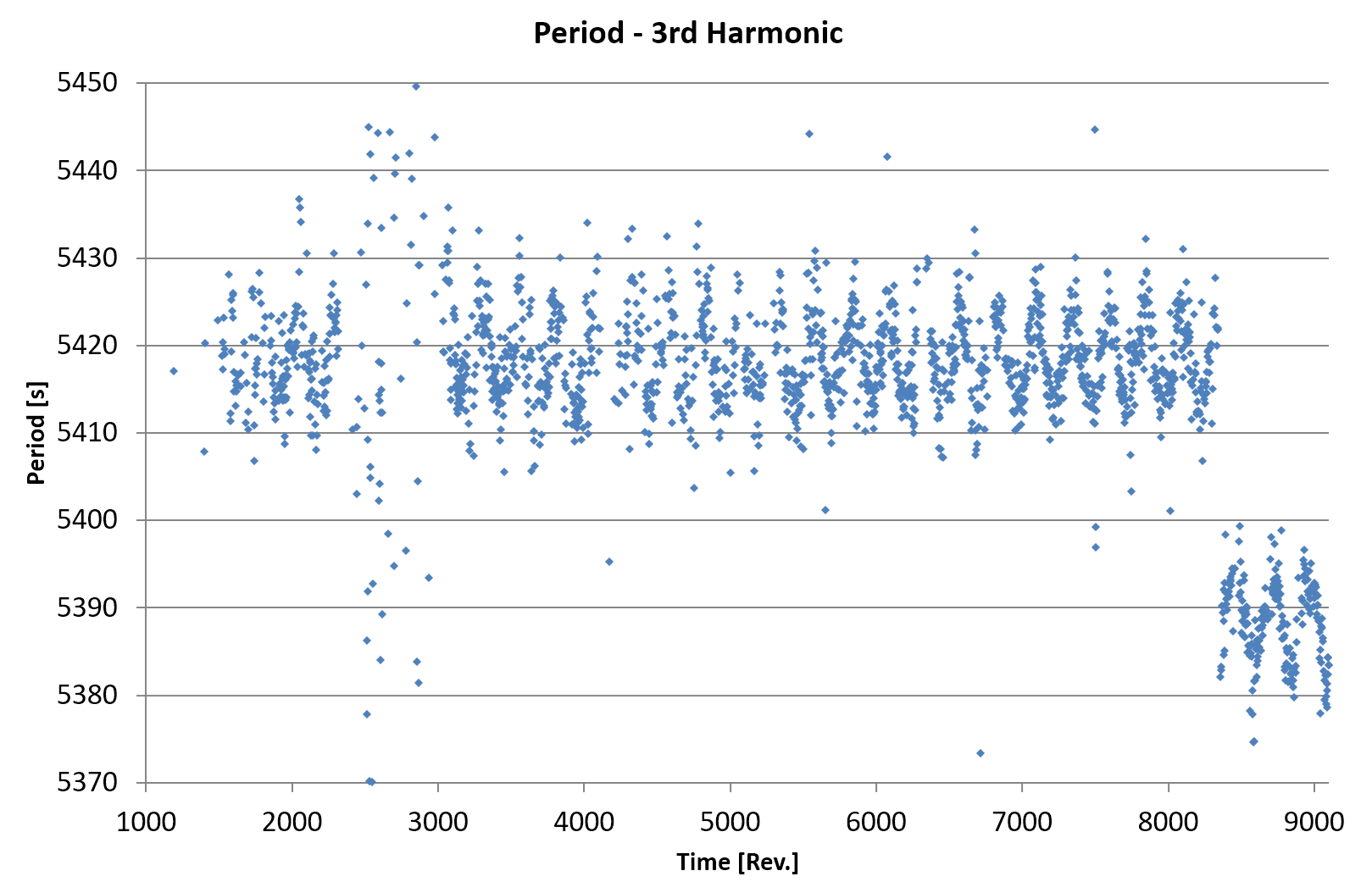}
   \end{subfigure} 
      \caption{Evolution of the DFT estimated periods (in seconds). The different panels depict the temporal variations of the periods of the fundamental and the three main harmonics. Each data point is for a 10 Rev period.}
         \label{fig:4periods}
\end{figure}

The lowest four frequency components of the DFT analysis of the BAV periodicity are shown separately in the four panels of Fig. \ref{fig:4periods}, as function of time for the whole DR4 duration, sampled at 10-Rev intervals.

The BAV period estimate shows quite a good signal over most of the interval, although the plots in Fig. \ref{fig:4periods} evidence noisy regions (e.g. from about Rev 2300 to Rev 3000) in which the algorithm responses appear quite far from typical.
These features will be discussed in Sec. \ref{ss:quietzone} and \ref{ss:turbulentzone} below.
Also, as expected, period estimates of higher harmonics (lower panels of Fig. \ref{fig:4periods}) are progressively less apparent with respect to noise (see also section \ref{s:bavamplitude}).

From Fig. \ref{fig:4periods}, the oscillatory trend of the BAV period estimates is evident, over a typical time elapse close to 62.5 $days$. 
This value is quite close to the precession period of Gaia's spin axis (62.97 $days$), therefore it is quite natural to venture the supposition that the two phenomena are related (possibly with some interaction with the satellite orbit). 
In effect, precession, by changing the spin axis direction with respect to the Sun, contributes to modifying the thermal input modulation, slightly anticipating or delaying the phase on any specific point of the satellite (e.g. of an hypothetical thermal coupling "hot spot") during several subsequent revolutions. 
This, in turn, will shorten or prolong the thermal perturbation as seen by the payload. 

An interesting feature of the four plots is the discontinuity seen around Rev 8346. 
Indeed it coincides with the end of the nominal mission and the beginning of the extended phase, where a different scanning law, with a different precession, was commanded (see Table \ref{table:DR2Events}).
It appears quite evident that the payload doesn't seem substantially affected by the event, confirmed also by the plots in the following sections.

Also noteworthy is the loss of any clear trends in the higher harmonics ($i>0$) between Revs 2330 and 3020.
This interval is demarcated by two important satellite events, as discussed in section \ref{s:23303020} below.

\subsection{BAV Amplitude}
\label{s:bavamplitude}  

\begin{figure}
   \centering
   \begin{subfigure}{0.4\textwidth}
    \includegraphics[width=7.5cm]{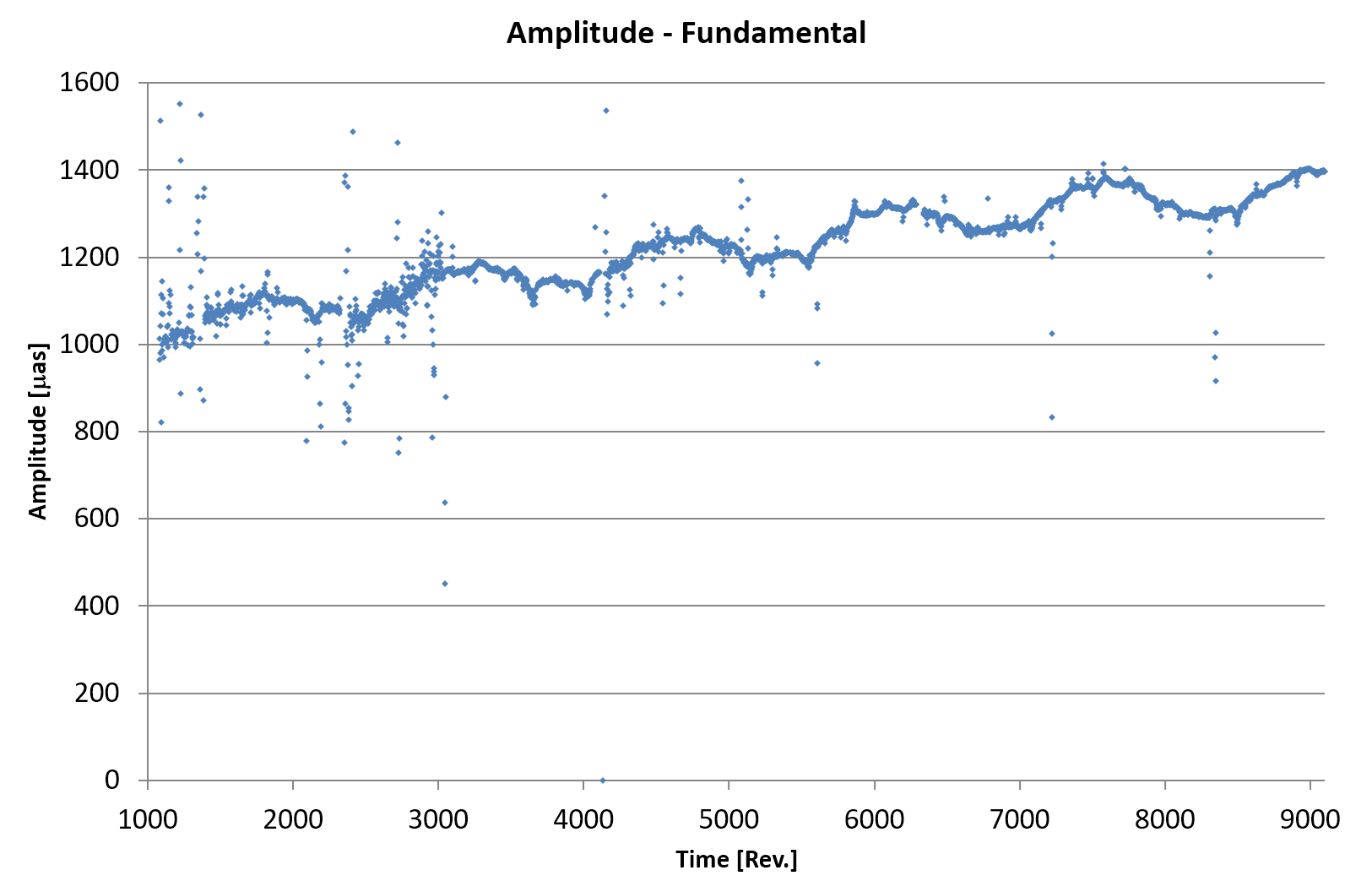}
   \end{subfigure}
   \begin{subfigure}{0.4\textwidth}
    \includegraphics[width=7.5cm]{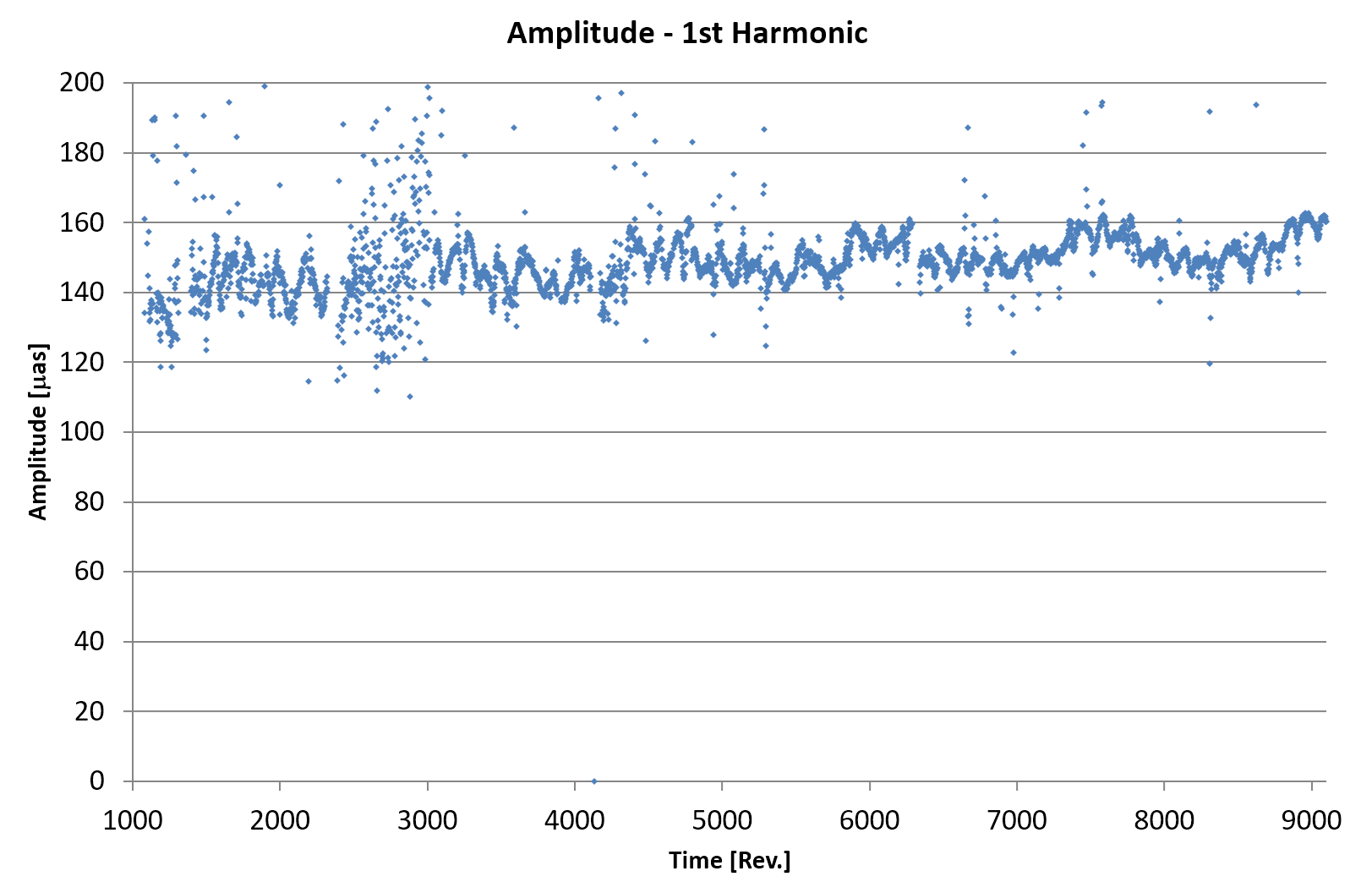}
   \end{subfigure}
   \begin{subfigure}{0.4\textwidth}  
    \includegraphics[width=7.5cm]{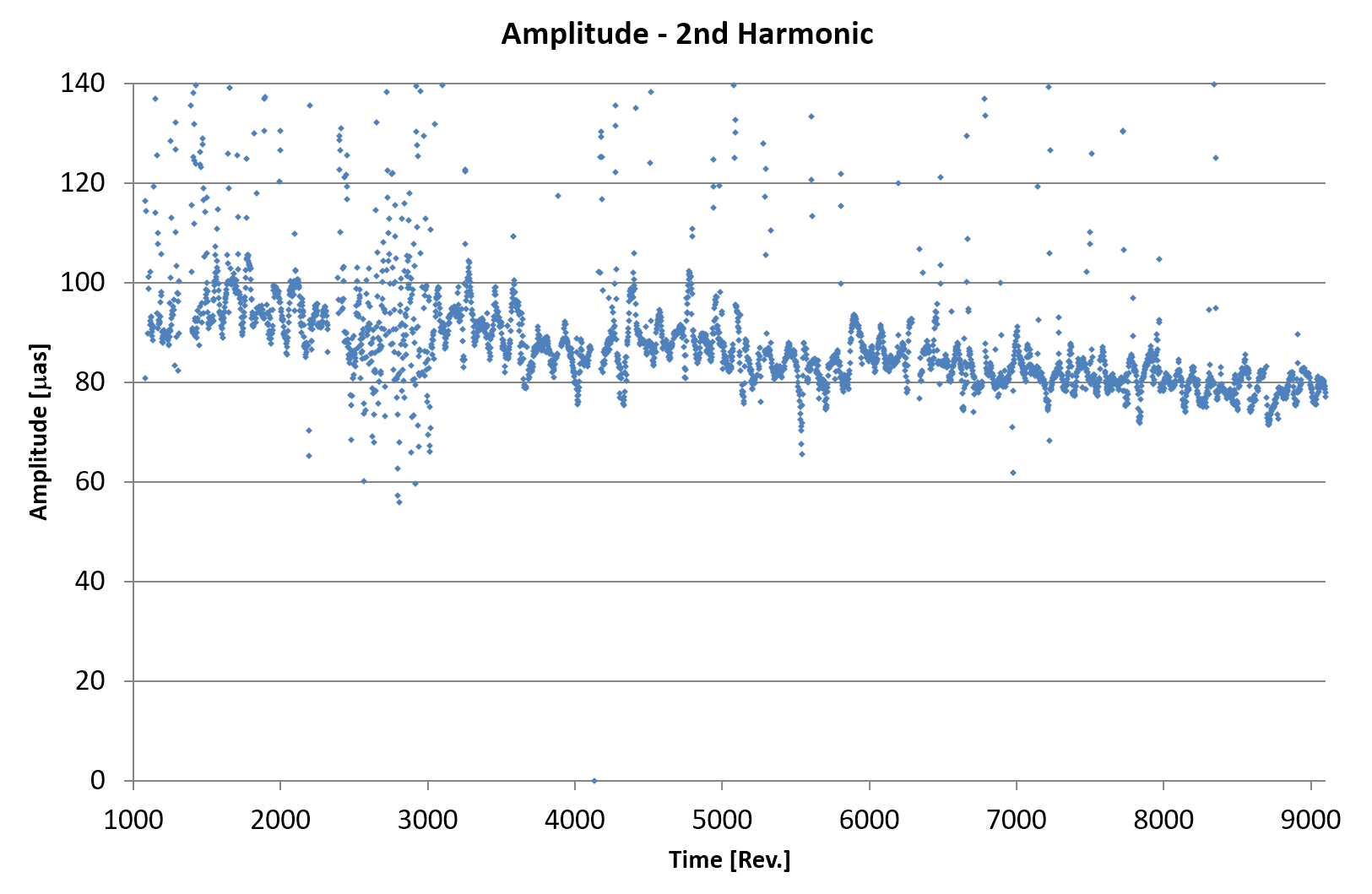}
   \end{subfigure}
   \begin{subfigure}{0.4\textwidth}
    \includegraphics[width=7.5cm]{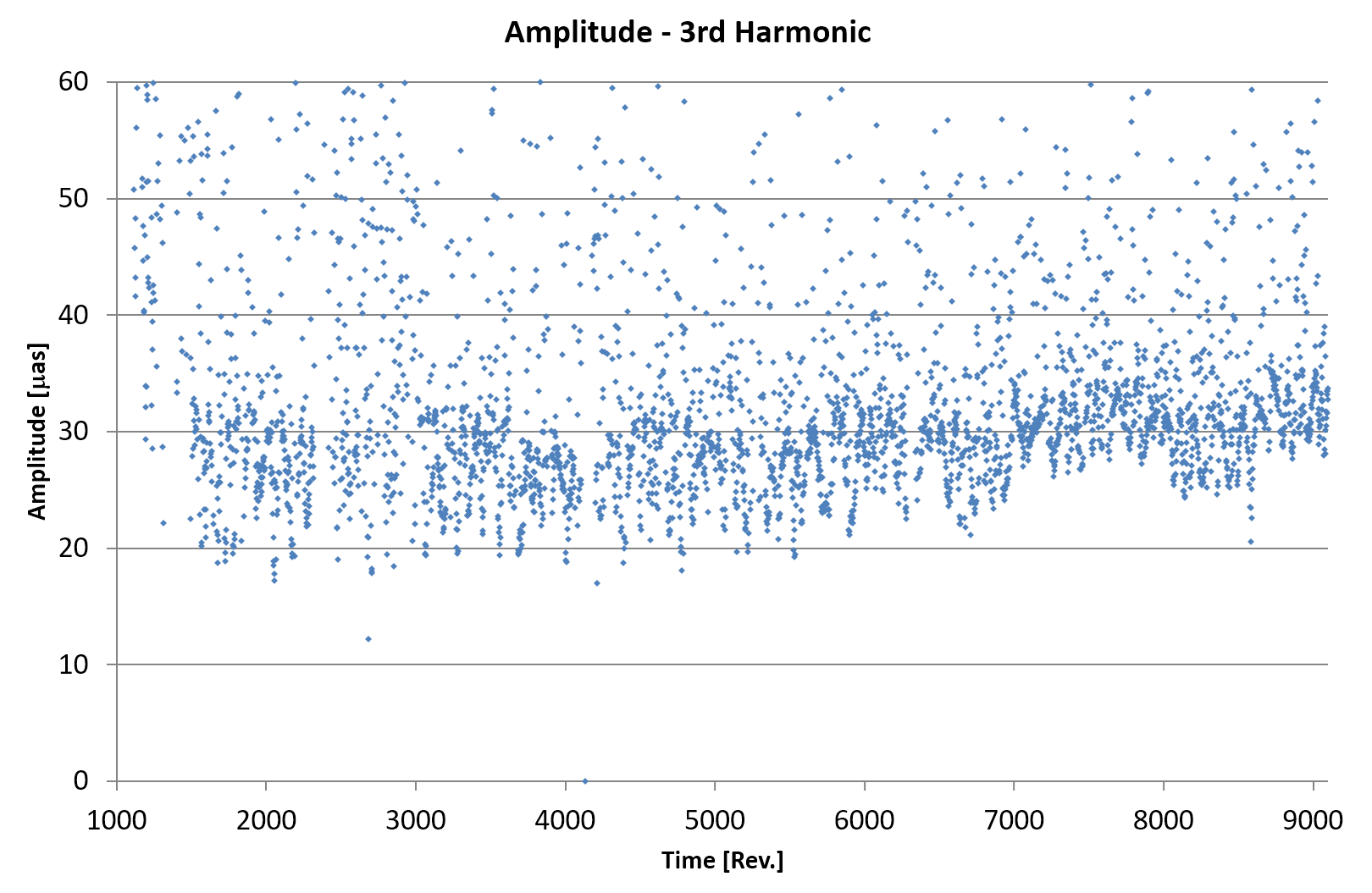}
   \end{subfigure} 
   \caption{Evolution of the DFT estimated amplitudes (in $\mu as$). The different panels, top to bottom, depict the variations of the amplitudes of the fundamental and three main harmonics. Each data point is for a 10 Rev period.}
\label{fig:4amplitudes}
\end{figure}

The results for the Fourier amplitudes obtained through the analysis of the 10-Rev time series are graphically shown in Fig. \ref{fig:4amplitudes}. 
The presence of a significant contribution to the BAV amplitude at about 1/2, 1/3 and 1/4 of the spin period is confirmed by all BAV measurements. 

Localized larger spreads appear in Fig. \ref{fig:4amplitudes}, in particular around regions affected by larger noise; this is the case after the three decontaminations events near Rev 1318, Rev 2325, Rev 4112, and in the 2330 - 3020 Rev interval.

\begin{figure}
   \centering
    \includegraphics[width=7.5cm]{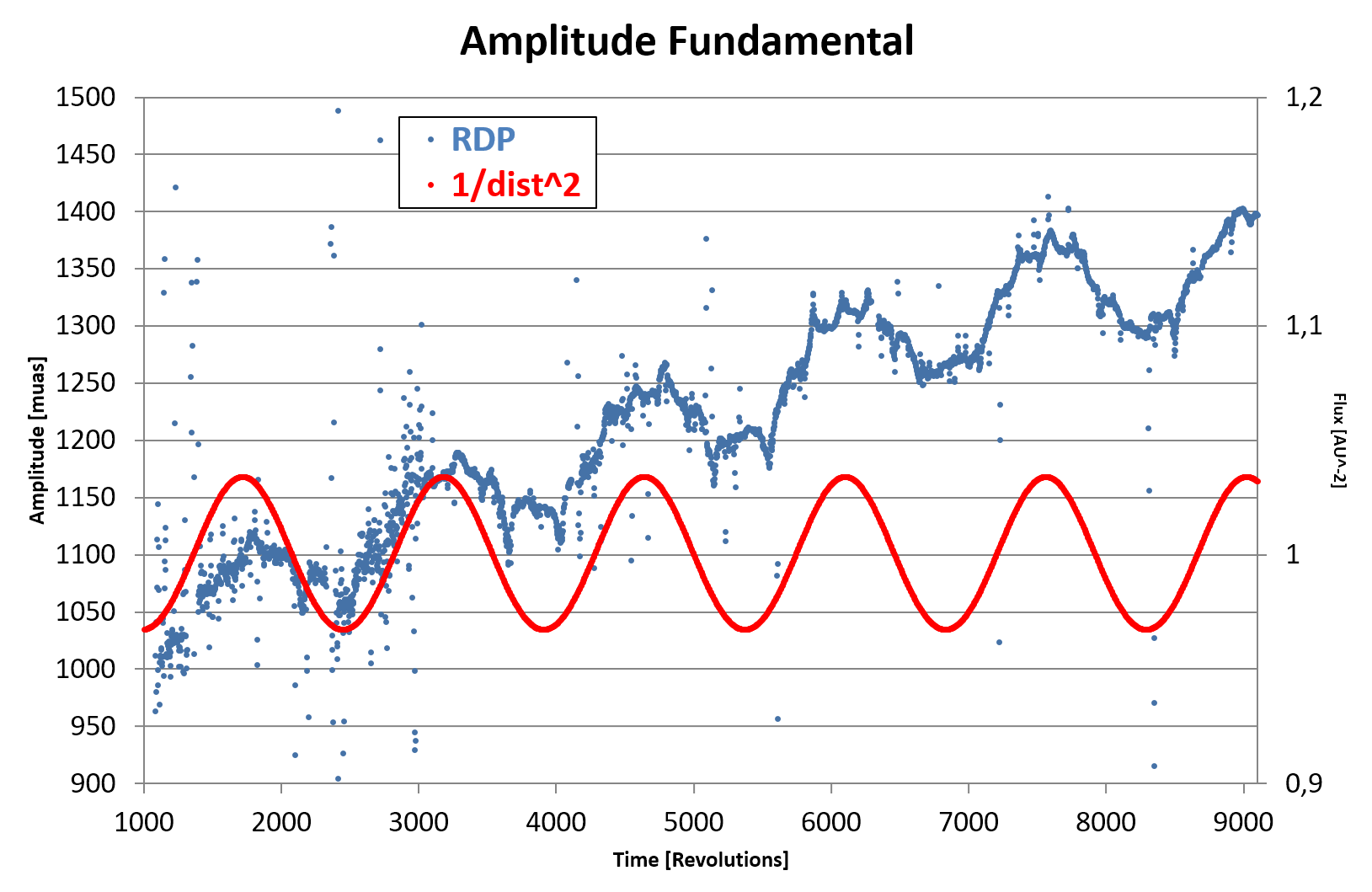}
      \caption{Comparison of fundamental amplitude (Fig. \ref{fig:4amplitudes} top panel), and the orbit-related solar irradiance (red line, arbitrary units), proportional to inverse squared of the Sun-satellite distance as discussed in sec \ref{s:bavamplitude}.}
         \label{fig:efemerides}
\end{figure}

Another feature that can be clearly seen in the top panel of Figure \ref{fig:4amplitudes} is the presence of six oscillations, each lasting $\simeq$ 1500 Revs that are clearly connected with the satellite yearly motion (i.e. about 1460 Rev) on its Lissajous orbit around the L2 point of the Earth-Sun system.
This yearly variation in the BAV amplitude is further corroboration of the hypothesis that the BAV is driven by solar flux, which is inversely proportional to the Sun-satellite distance squared, as shown in Fig. \ref{fig:efemerides}.

\begin{figure}
   \centering
    \includegraphics[width=7.5cm]{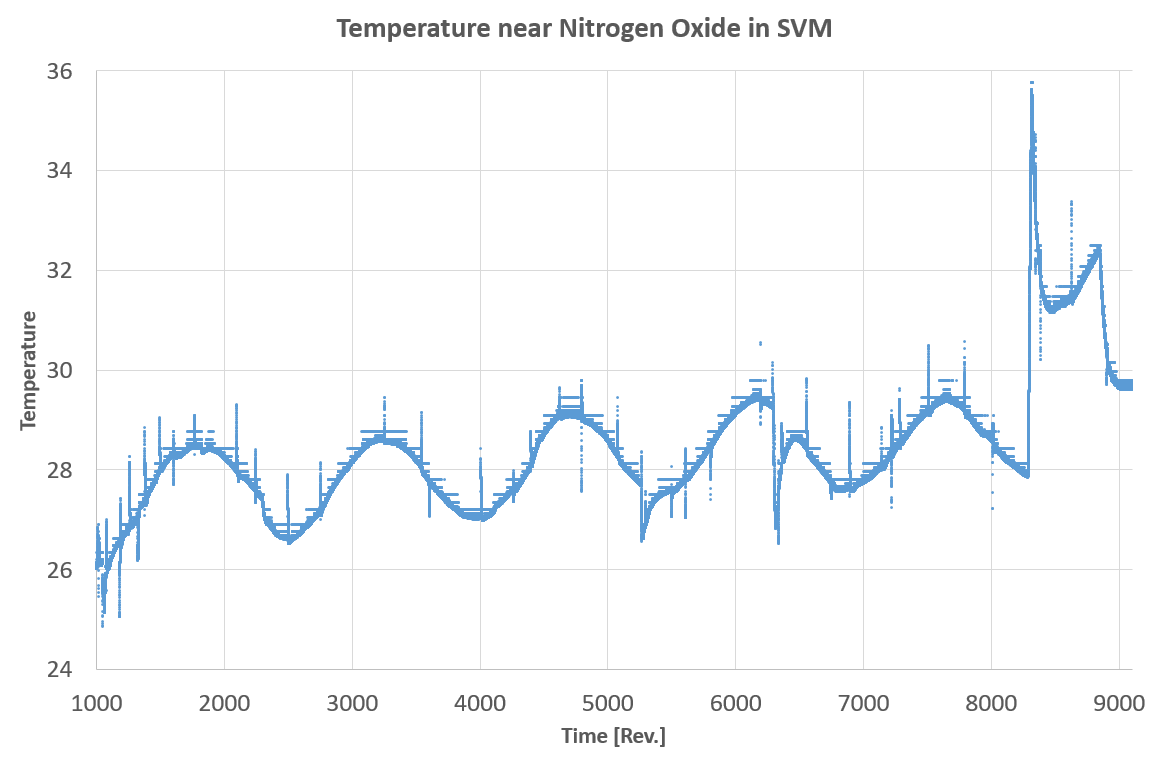}
      \caption{Temperature measured by thermistor NEI00056 located on the tank that contains nitrogen oxide.}
         \label{fig:svm}
\end{figure}

The impact of the Sun heating can be also seen looking at Figure \ref{fig:svm}, where the temperature of a thermistor located in the service module (SVM) is displayed.
Aside for the clearly visible turbulences induced by the safe modes that occurred, it is clear that the Sun heating plays a role in the thermodynamics of the payload as expected.
Insulation from the Sun, given by the sunshield, only diminishes, but does not fully eliminate insolation effects.

\subsection{Random noise of single BAV measurements.}
\label{ss:bavnoisediscussion}

\begin{figure}
   \centering
    \includegraphics[width=7.5cm]{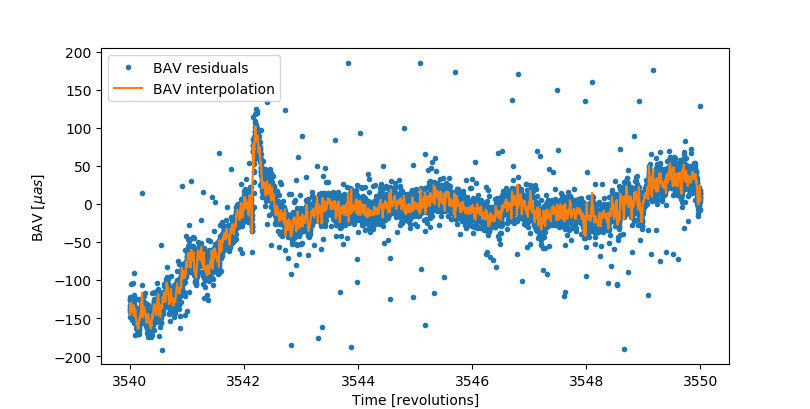}
      \caption{The blue dots are RDP BAV residuals for a 10 Rev AVU/BAM pipeline run (revolutions 3541 through 3550) after subtraction of the data-derived Fourier representation (Eq. \ref{eq:fourierbav}) from the individual RDP measurements. The orange interpolation shows the results of the application of the Savitzky-Golay filter to the residuals (see text for details).}
         \label{fig:Bavresiduals}
\end{figure}

The a-posterori estimation of the random (rms) noise of each individual BAV measurement is, in turn, a way of assessing the quality of our pipelines. 
A simple, yet effective, method of back-estimating the rms of individual BAV measurements (at the $\sim$ 24 $s$ sampling period) is to look at the BAV residuals after subtraction of the model in Eq. \ref{eq:fourierbav} (the Fourier part limited to the first four, statistically significant, frequencies) fitted to the $BAV(t)$ measurements as described above.
The blue points in Fig. \ref{fig:Bavresiduals} show such BAV residuals for a 10 Rev run (between Rev 3541 to Rev 3550) of the AVU/BAM pipeline, picked at random among the regular (typical) periods of science operation (see Fig. \ref{fig:AmplitudeEvents} and section \ref{ss:quietzone}).
The orange trace in Fig. \ref{fig:Bavresiduals} is then the result of interpolating the residuals through the Savitzky-Golay filter (with polynomial order 3 and window size 21 samples), which picks up most of the unmodelled (systematic) parts still present, and clearly visible, in the first two revolutions (3541 and 3542) and at the start of the third (3543), and, to a lesser extent, in the last revolution of this segment.

\begin{figure}
   \centering
    \includegraphics[width=7.5cm]{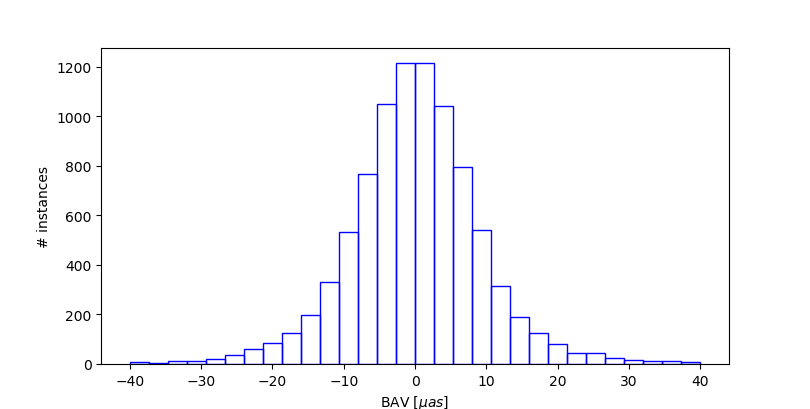}
      \caption{The subtraction of the Savitzky-Golay interpolation (orange curve) from the actual residuals (blue dots), both shown in Fig. \ref{fig:Bavresiduals}, results in the histogram presented here. Its parent distribution is very well approximated by a Gaussian distribution of zero mean and rms $\simeq$ 14 $\mu as$, providing an a-posteriori estimation of the BAV single measurement error. }
         \label{fig:Bavresidualshist}
\end{figure}

By subtracting the interpolating curve from the actual BAV residuals, we obtain the histogram in Fig. \ref{fig:Bavresidualshist}, whose rms is $\simeq$ 14 $\mu as$, with a sample distribution very close to a Gaussian, and mean appreciably close to zero.
Many other measurement segments provide comparable noise, in the sense of random fluctuations around the measured mas-scale variations.
This a-posteriori estimation of the error of a single BAV measurement includes both BAM noise and unmodelled component of payload disturbances. 
For the 10 Rev example considered, this estimated single-measurement noise, scaled to 900 $s$, translates into a $\sim$ 2 $\mu as$ RMS, satisfying the requirement that the BAM device be able to monitor BAVs to the µas-levels on time scales of $\simeq$ 15 minutes.
Taking into account that the BAV sinusoidal signal, introduced by thermoelastic perturbations, has an amplitude of 1 $mas$, the single BAV measurement error is quite good and BAM data appear reliable, at least, at the $\simeq$ 10 $\mu as$ level.

\subsection{Satellite Events}
\label{s:satelliteevents}

\begin{figure*}
   \centering
    \onecolumn\includegraphics[width=15cm]{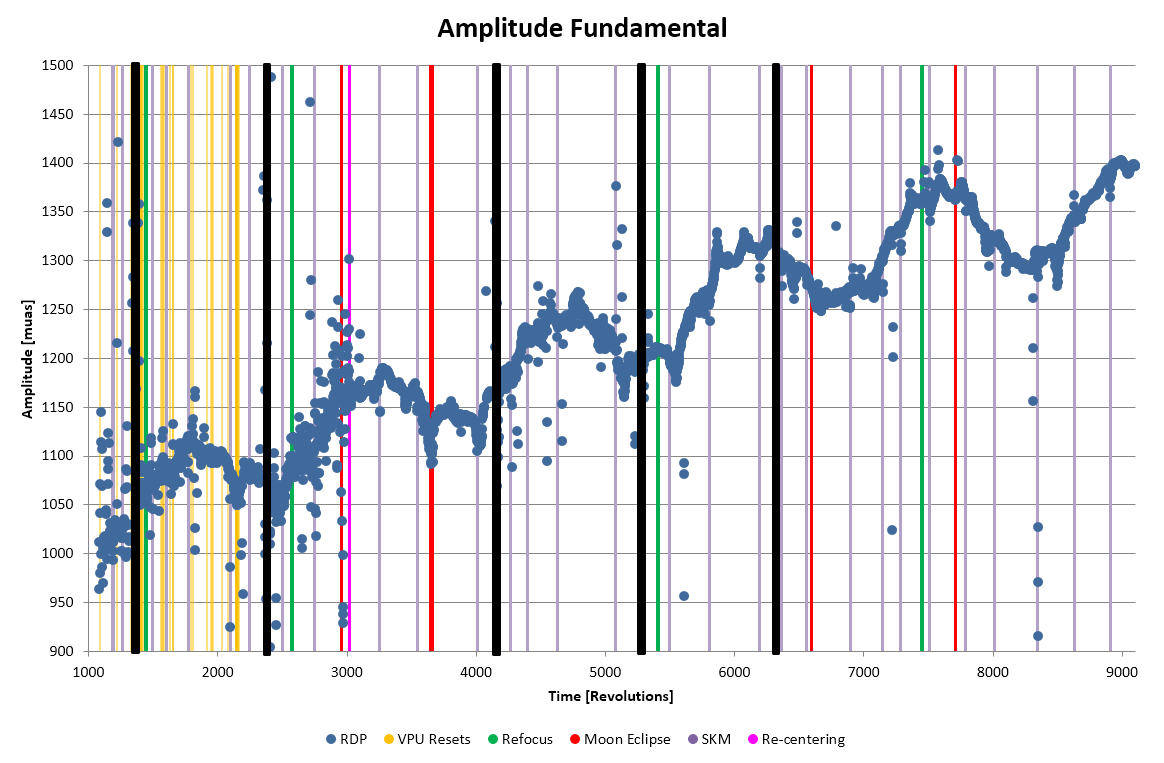}
      \caption{Top panel of Fig. \ref{fig:4amplitudes} with superposed some of the satellite events listed in Table \ref{table:DR2Events} and \ref{table:DR2VPU}. The black bands represent Decontamination and Safe Mode events. The sole purpose of the figure is to give an overall overview of the complexity of events affecting the life of the Gaia mission (some also impacting the BAM measurements). For instance, note how the many VPU resets (listed in Table \ref{table:DR2VPU}) are present only in the first part of the mission, and in particular after SKM \#17 around 2247 Rev (Table \ref{table:DR2Events}), a software patch was deployed to solve the issue.}
         \label{fig:AmplitudeEvents}
         \twocolumn
\end{figure*}

In this section we relate the BAV behavior to known satellite disturbance events, listed in Tables \ref{table:DR2Events} and \ref{table:DR2VPU}, potentially associated with payload perturbations. 
The temporal coincidence is shown in Fig. \ref{fig:AmplitudeEvents}, where some of the event time stamps (with a supposed higher impact) are superposed to the top panel of Fig. \ref{fig:4amplitudes} showing the BAV amplitude of the fundamental component. 

We remark that the first 66 months of Operations are very crowded with events, mainly in the first two years, due to fine tuning of payload operation  and bug corrections in the post commissioning period. 
The heaviest effect is due to Decontaminations (discussed in sec. \ref{ss:turbulentzone}) and Safe Modes.
Nevertheless, in many cases the information retrieved via the standard-mode fringe acquisition and reduction process is insufficient to identify and characterize specific events as the unique cause of a given perturbation registered by the BAM. 
The understanding of such a complex system, as Gaia is, and the impact of the thermal input in the L2 environment, need a deeper analysis as well as specific side tests that could not be carried out during science operations.
At this stage, we focus on a purely empirical classification of intervals (see the following sections).
The discrepancies found are always in correspondence with some events and their intensity, while the behavior appears to be compatible with the trend of the thermal input.
Indeed, the $\sim$6-hrs amplitude variation is due to the Sun's position relative to the payload, and this has a quasi-instantaneous effect (\citet{2012A&A...538A..78L}, \citet{2016A&A...595A...2G}, \citet{2016A&A...595A...1G}).
The redistribution of the heat inside the payload follows more complex paths, and the thermal equilibrium has to cope with internal transmission (reasonably fast), and external irradiation (complex due to satellite geometry).

\subsection{Time intervals classification}
\label{s:peculiarintervals}

In this section, we focus on intervals characterized by specific behaviors of the BAV estimates. 
We identify two classes of intervals, depending on increasing noise level, and labeled as "quiet" and "turbulent", respectively. 
We address the feasibility of investigations aimed at the identification of correlation and, eventually, of the underlying physical mechanisms involved.

The BAV estimates evidence that the BAM instrument is highly sensitive to payload perturbations, e.g. induced by thermal variations. 
As mentioned above, the BAV variation over the approximately six hour satellite revolution is mainly due to the relative orientation of the satellite with respect to the major thermal input, i.e. the Sun. 
However, given the challenging measurement sensitivity, any other (thermal-related or not) payload variation is likely to be seen by the BAM.
In addition to the Sun, two other possible sources of perturbation are:

   \begin{enumerate}
      \item internal redistribution of local heat excess (when the system is settling toward thermal equilibrium after, e.g., decontamination);
      \item power dissipation fluctuations, e.g., in the detectors subsystem. 
   \end{enumerate}

\subsubsection{Quiet interval}
\label{ss:quietzone}

This is the ideal scenario for astrometry, where the disturbances to the measurements are reduced.
Over the DR4 period, it appears from Fig. \ref{fig:AmplitudeEvents} that a comparably long quiet zone can only be found in the second half of the overall interval, whereas the first two years are quite turbulent. 
We focus on the fundamental component of the Fourier expansion (Eq. \ref{eq:fourierbav}) and, as already stated, similar behavior can be observed for the other components, although with decreasing signal to noise ratio.
\begin{figure}
   \centering
    \includegraphics[width=8cm]{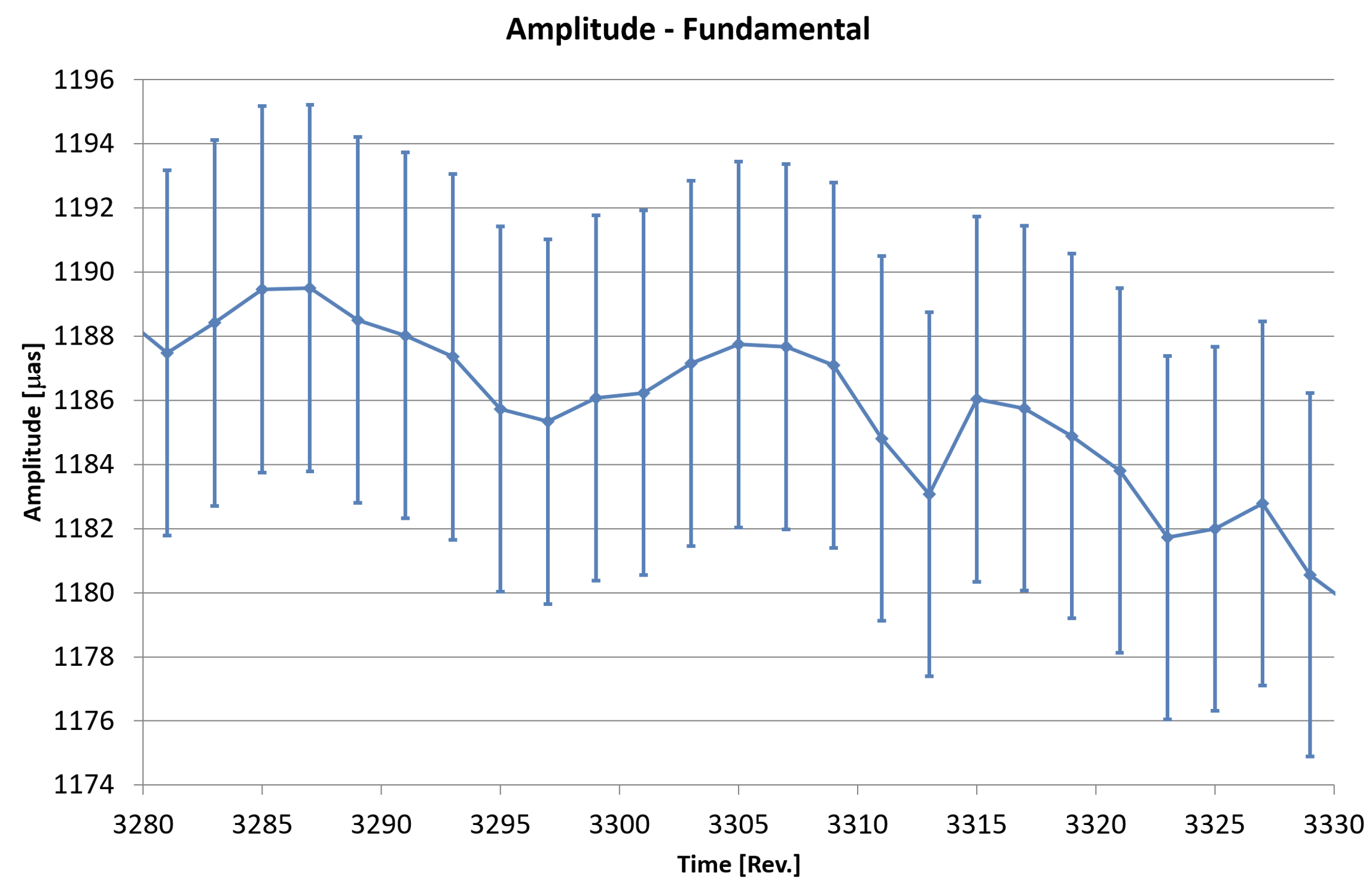}
      \caption{Typical behavior in a quiet interval. The plot shows a zoom of Fig. \ref{fig:4amplitudes} for the interval 3280-3330 Rev. Note that the error bar is referred to the amplitude of the fundamental component only, and not to the (total) BAV estimation.}
         \label{fig:AmplitudeQuiet}
\end{figure}
As an example, Figure \ref{fig:AmplitudeQuiet} shows the output of the RDP algorithm for the interval 3280-3330 Rev.

\subsubsection{Turbulent interval}
\label{ss:turbulentzone}

\begin{figure}
   \centering
    \includegraphics[width=8cm]{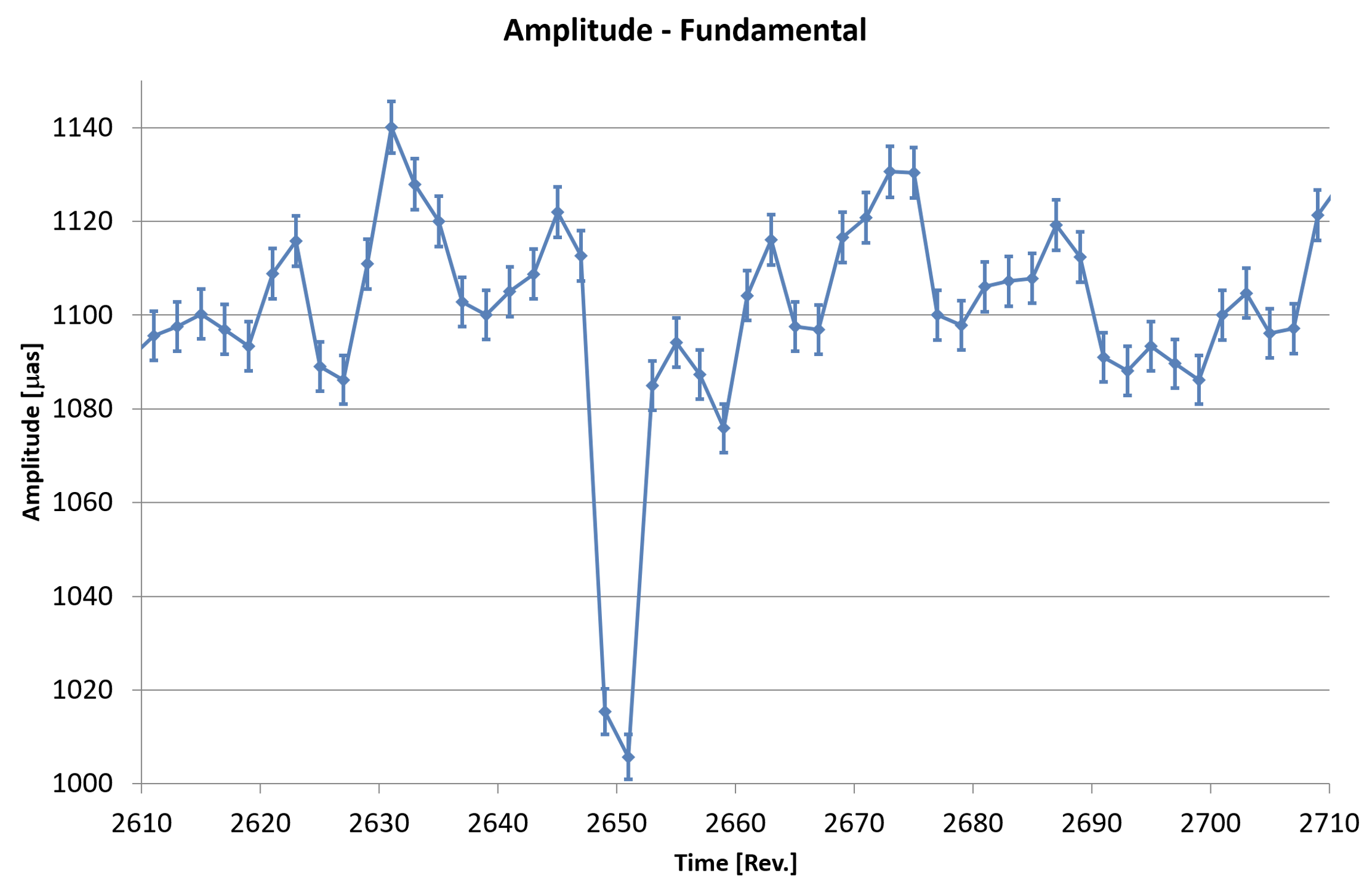}
      \caption{Typical behavior of a turbulent interval. The plot shows a zoom of Fig. \ref{fig:4amplitudes} in the interval 2610-2710 Rev.}
         \label{fig:AmplitudeTurbulent}
\end{figure}

We use the words "Turbulent interval" for any of those time periods, usually associated with conspicuous events, in which the BAM signal is strongly perturbed, and consequently the response of RDP is affected by large excursions. 
We have chosen the interval between Rev 2610 and Rev 2710 as an example (Figure \ref{fig:AmplitudeTurbulent}) because it is just after the decontamination procedure that happened on June 3rd, 2015 (see Table \ref{table:DR2Events}).
A decontamination is an event where some of the payload mirrors are heated up in order to evaporate the chemical components that are deposited over the reflective surfaces.

\subsubsection{The case of the 2330 - 3020 Rev interval}
\label{s:23303020}

The huge variability in the 2330 - 3020 Rev interval, clearly visible in, e.g., Fig. \ref{fig:4periods} and Fig. \ref{fig:4amplitudes}, deserves a more detailed discussion.
In this interval the algorithm appears to produce outputs with increased scatter.
The explanation is relatively simple and related to the satellite events (Sec. \ref{s:satelliteevents} and Table \ref{table:DR2Events}).
Indeed, at 2330.617 Rev the payload was subjected to the second decontamination campaign.
This scenario is usually related to large thermal disturbances to all payload components, similarly to the case of the first and third decontaminations, at 1316.492 Rev and 4112.292 Rev.
However, at 2330.617 Rev the analysis showed a much increased effect compared to the other decontaminations.
Indeed, after the second decontamination, it took some time to the Payload Expert group to realize that the FOV2 BAM readout window was not properly centered, resulting in a bad sampling of the fringes thus cutting part of the interferogram shown in Fig. \ref{TypicalFringes}.
This resulted in a lower signal, and it is inconsistent with the fringe patterns of nominal operation periods.
To recover from this occurrence, at 3018.714 Rev, a re-centering activity for FOV2 was performed, and the window was shifted by 52 pixels across scan (13 samples binned by 4).
Before recovery, the bad window centering produced low contrast fringes, hence the "cloud" effect visible for this interval in Fig. \ref{fig:4periods} and Fig. \ref{fig:4amplitudes}.

To further prove this statement we conducted Fourier analysis, exactly like the one described in section \ref{ss:philosophyforfourieranalysis}, but separately on the data sets of each FOV (those described in sec. \ref{ss:measurements}).
\begin{figure}
   \centering
   \begin{subfigure}{0.4\textwidth}
    \includegraphics[width=8cm]{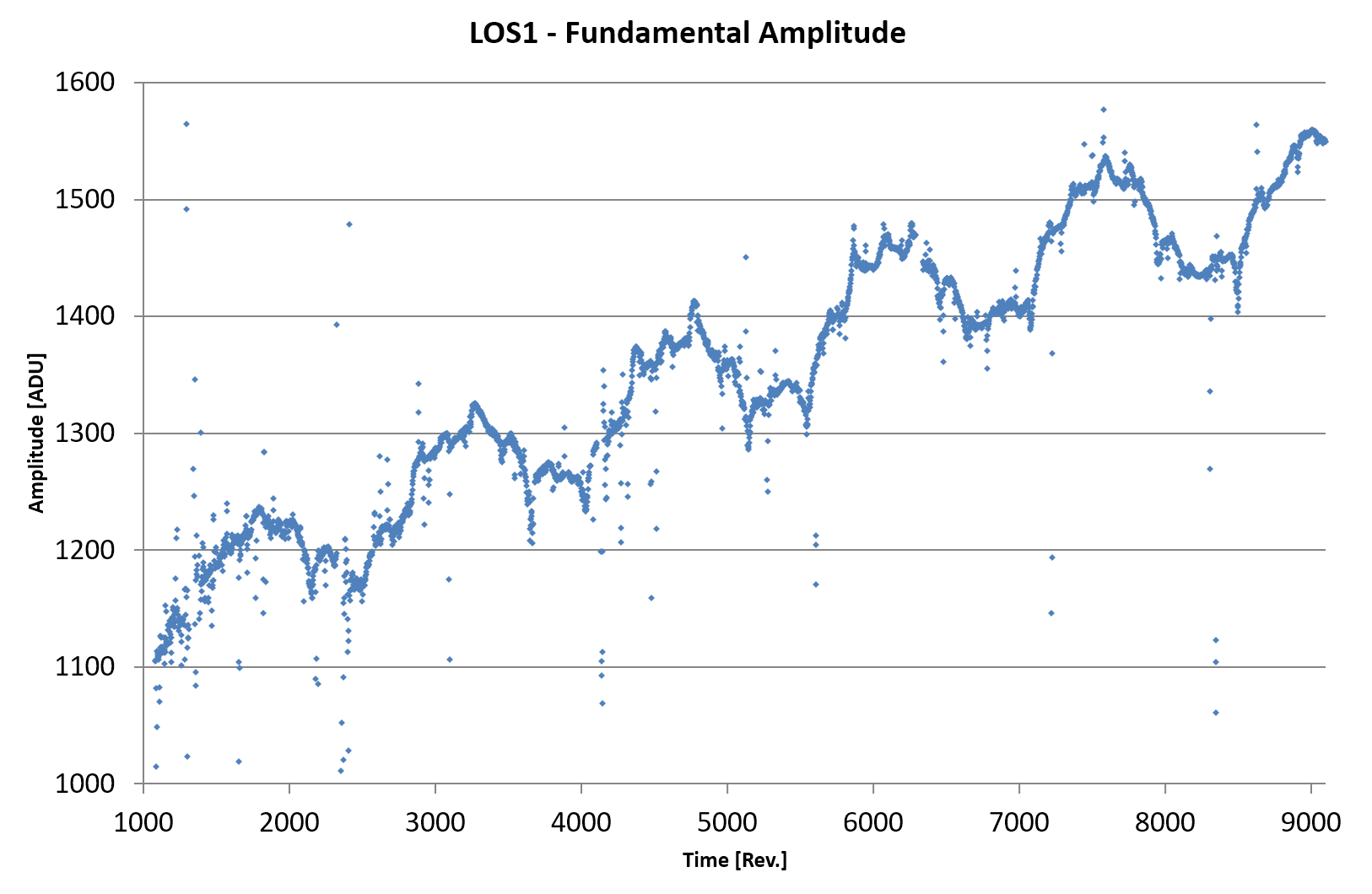}
   \end{subfigure}
   \begin{subfigure}{0.4\textwidth}
    \includegraphics[width=8cm]{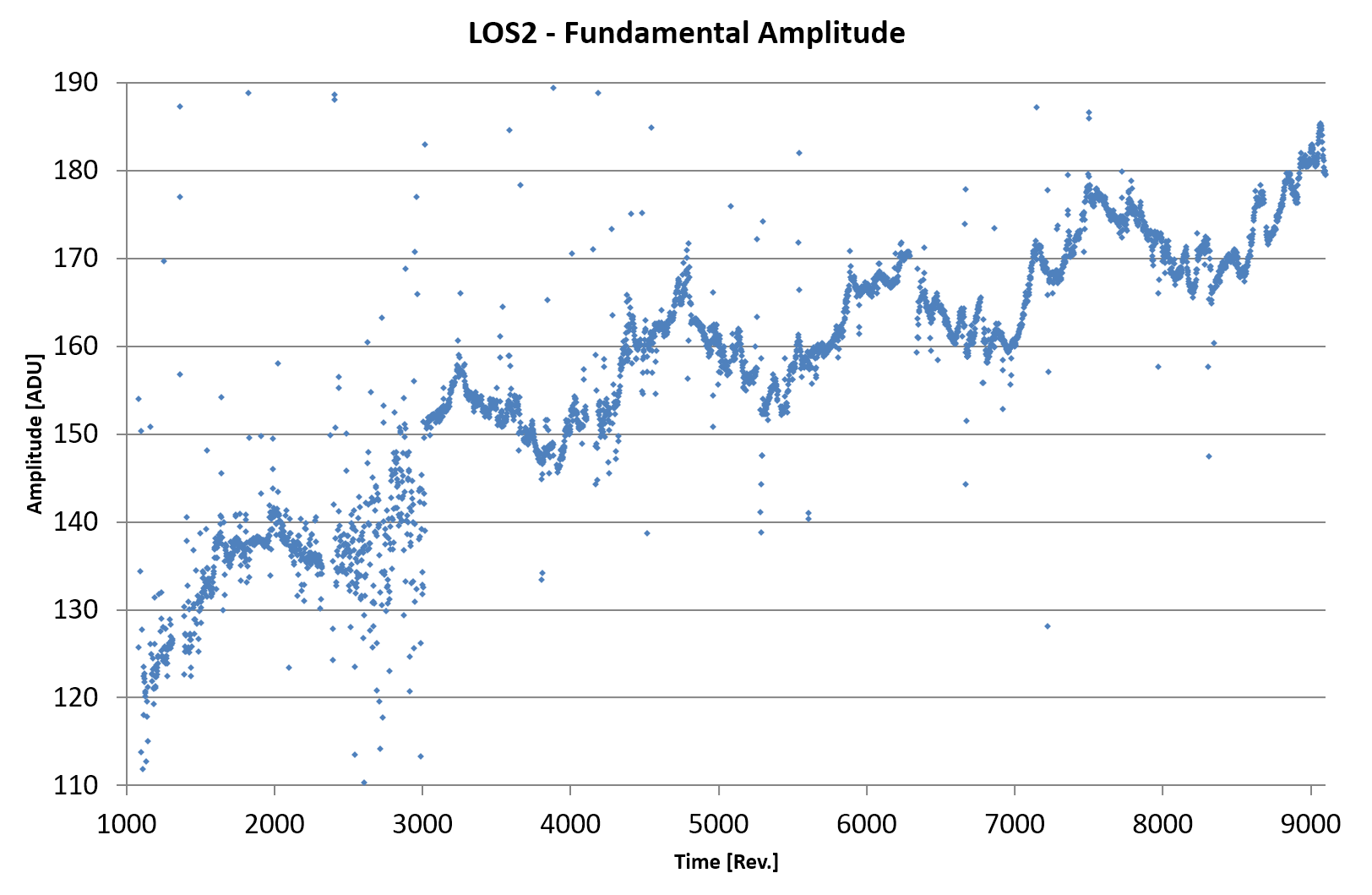}
   \end{subfigure}
      \caption{Evolution of the DFT estimated fundamental amplitudes (in $\mu as$) for each telescope: FOV1 (upper panel) and FOV2 (lower panel). Each data point is for a 10-rev period.}
         \label{fig:2losamplitudes}
\end{figure}

Results of the Fourier analysis on the current range are reported in Figure \ref{fig:2losamplitudes}.
It is quite clearly visible that the "cloud" effect is due only to the LOS2 component, the one mis-centered.
The impact of Re-centering can be seen also in the flux variation over time as discussed in section \ref{ss:fringeflux}, in particular the red line of Figure \ref{fig:FluxDr2}.

\section{Monitoring of other fringe-related properties}
\label{s:otherproperties}

In this section we briefly describe some additional quantities that are estimated together with the BAV-LOS described in section \ref{ss:measurements}.
In particular we focus on Fringe Period and Fringe Flux and their relation with the satellite events reported in Table \ref{table:DR2Events} and Table \ref{table:DR2VPU}.

\subsubsection{Fringe Period}
\label{ss:fringeperiod}

The Fringe spatial Period is the characteristic signal oscillation length in the fringe pattern of each BAM raw image ($FP$ in equation \ref{eq:Fringe}).
Equation \ref{eq:FringePeriod} describes, for an ideal system, the $FP$ dependance on laser wavelength $\lambda$, focal length $f$ and baseline $b$ (i.e., the separation of the laser beam pair feeding the optical path to each telescope).
\begin{equation} 
  \label{eq:FringePeriod}
{FP} = \frac{\lambda f }{b}
\end{equation}

\begin{figure}
   \centering
    \includegraphics[width=8cm]{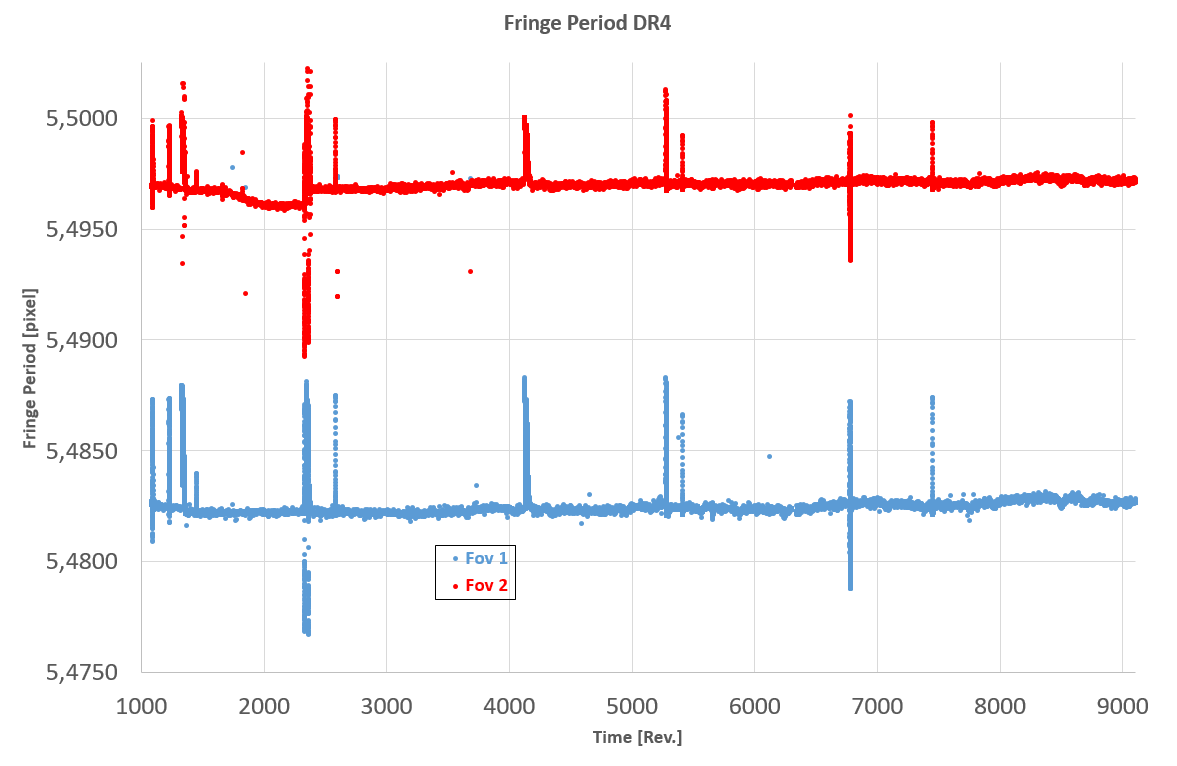}
      \caption{Fringe Period plot for the two FOVs in the DR4 interval. One pixel is 10 $\mu m$.}
         \label{fig:PeriodDr2}
\end{figure}

Figure \ref{fig:PeriodDr2} shows the output of estimating $FP$ during the DR4 interval expressed in pixel units (1 pixel is 10 $\mu m$).

The main remark is that the fringe period is quite stable throughout DR4, with some discontinuities in correspondence of some satellite events.
Comparing Figure \ref{fig:PeriodDr2} with Table \ref{table:DR2Events} and Table \ref{table:DR2VPU}, it is possible to identify disturbances related to some of the satellite events and their consequences on fringe pattern perturbations.
The three decontaminations at \textasciitilde 1316 Rev, \textasciitilde 2330 Rev, and \textasciitilde 4112 Rev cause a huge oscillation of the estimated Fringe Period.
We can also see the effect of the refocusing procedure (inducing a peak), in correspondence of \textasciitilde 1443 Rev and \textasciitilde 2574 Rev.
Another event quite evident is the safe mode occurring just before the DR1 interval at \textasciitilde 1047 Rev, that causes huge oscillations in Fringe Period values, as well as the safe modes that occurred at \textasciitilde 5263 Rev and \textasciitilde 6293 Rev.
All these events can indeed be associated with a macroscopic change of the payload parameters, like, e.g., the equivalent focal length $f$, due to an actual mechanical displacement (i.e., for the refocusing), or induced by thermo-mechanical settling following, e.g., safe modes or decontaminations.
The last among the most evident features in Fig. \ref{fig:PeriodDr2}, is the double peak between the safe mode and the first decontamination.
They are the effect of a Video Processing Unit (VPU) switch off at \textasciitilde 1088 Rev and \textasciitilde 1221 Rev (first two events reported in Table \ref{table:DR2VPU}).
At that time the VPU switch off caused a PEM (Proximity Electronics Module) to also switch off.
Such an automatic event (later patched) is responsible for a thermo-mechanical excursion, due to lower power dissipation, affecting optical stability and mainly, to first order, that of the focal length.

\subsubsection{Fringe Flux}
\label{ss:fringeflux}

\begin{figure}
   \centering
    \includegraphics[width=8cm]{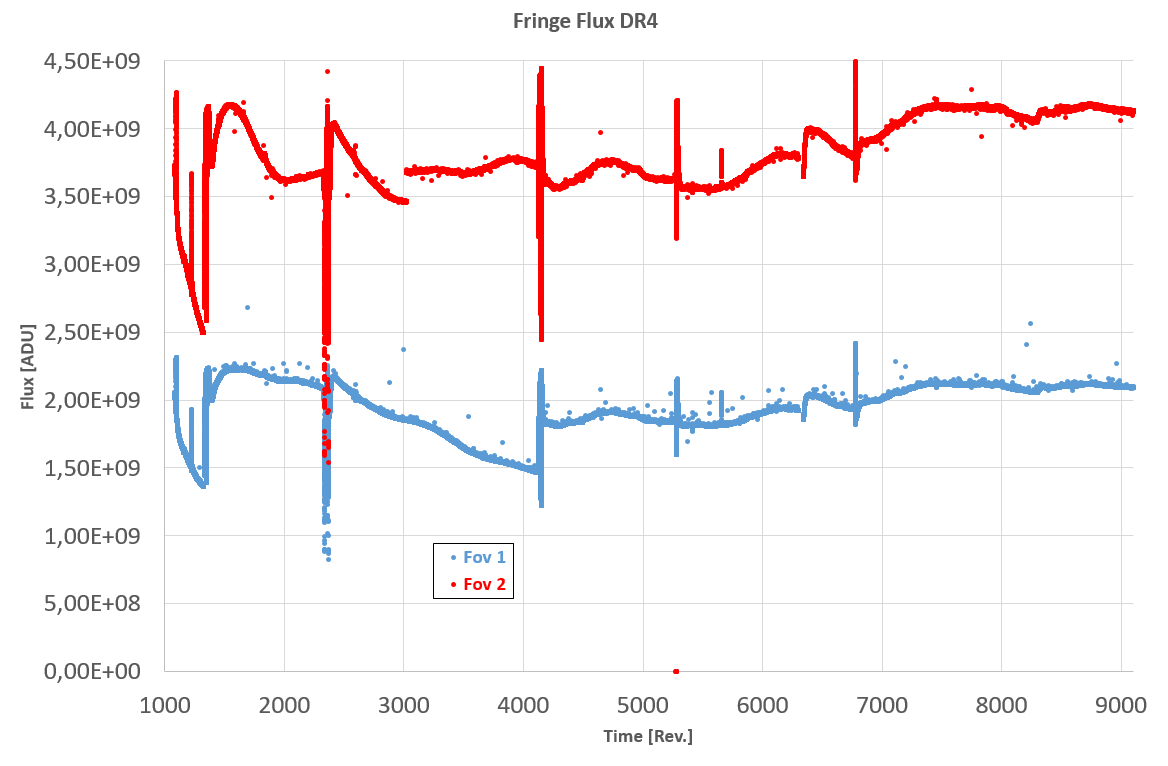}
      \caption{Fringe Flux plot for the two FOVs in the DR4 interval.}
         \label{fig:FluxDr2}
\end{figure}

Fringe Flux is calculated for each raw image as the sum of pixel values (in ADU) of each BAM frame (80 x 1000 samples).
Figure \ref{fig:FluxDr2} shows the output of our Fringe Flux estimation with time for the DR4 interval.
Note that the two FOVs have quite different mean values (around $2 \times 10^9$ ADU for FOV1 and about twice more, $4 \times 10^9$ ADU, for FOV2).
As mentioned earlier, this is intrinsic to the optical design of the BAM instrument (Figure \ref{TypicalFringes}).
As the BAM design involves a larger number of mirrors on the optical path to FOV1 compared to FOV2, and the efficiency of each reflection (\textasciitilde 95\%) induces a significant difference between the laser photon fluxes received for the two LOSs.
This is not an issue, since the signal to noise level of each channel is adequate for the desired measurement precision.

Fringe Flux appears to be more sensitive than Fringe Period.
As in the case of Fringe Period, the decontamination events produce huge oscillations in detected flux values due to the thermo-mechanical displacement of the payload, and the expected transient on the optical parameters during these events.
Figure \ref{fig:FluxDr2} shows also a decreasing flux trend on both FOVs in the three intervals before the corresponding decontaminations triggered by contaminants build-up on the optics. 
One event that is not evidenced by variations in the Fringe Period occurred at \textasciitilde 3018 Rev.
It is a re-centering of the BAM acquisition window aimed at maximizing the flux, and it was operated only for FOV2, as shown by the discontinuity in the plot at Rev. 3018.714.

The behavior of Fringe Period and Fringe Flux evidences that the analysis of fringe related properties assists in monitoring some optical parameters of the payload, mainly related to the opto-mechanical stability of the Gaia payload.

\section{Conclusions}
\label{s:conclusions}

The concept, implementation and operation of the BAM are reviewed and analyzed, in particular with reference to the time frame corresponding to the measurements taken for the realization of the fourth Data Release (DR4). 
Since the Gaia instrument appeared affected by an unexpected basic angle variation of about 2 $mas$ (peak to valley), associated with the approximately six hour revolution period of the satellite, BAM observations have a crucial role in the Gaia data reduction to reconstruct and eliminate the disturbance on astrometric estimates. 
Furthermore, a number of scheduled and/or unanticipated events perturbed nominal operations (decontaminations, refocusing procedures, and so on).
We show that BAM measurements evidence clear signature of most of those events, helping in their identification, and providing key information for possible data post-correction. 

The BAV measurements, provided by the AVU/BAM pipeline, are evaluated with Fourier techniques. 

The estimated BAV period evidences oscillations over time scales corresponding approximately to the precession period of the satellite's spin axis (i.e. 62.5 $days$), as shown in Fig. \ref{fig:4periods}.
Also, analyzing the oscillations of the fundamental component of the amplitude throughout the DR4 interval (Figure \ref{fig:efemerides}) there is a sinusoidal variation that appears related to small seasonal variations of the thermal balance, coupled to the solar input throughout the year.
The BAV amplitude evidences relevant frequency contributions up to the fourth harmonic, which might be an indication of non-linearity in the thermal diffusion within the satellite. 

An a-posteriori evaluation of the typical random noise of a single BAV measurement (at the sampling rate of $\sim$ 24 s) results in an rms of $\sim$ 14 $\mu as$. 
This measured noise, scaled to 900 $s$, translates into a $\sim$ 2 $\mu as$ RMS, compliant to the requirement that the BAM device be capable to monitor BAVs to $\mu as$-levels on time scales of $\sim$ 15 minutes.
Taking into account that the BAV sinusoidal signal, caused by thermoelastic perturbations, has an amplitude of 1 mas, the single BAV measurement error is quite good and we can state that the BAM data are reliable to the $\simeq$ 10 $\mu as$ level.

Events affecting the payload or parts thereof (e.g. temporary switch-off of some electronic units) appear correlated with clear variations of the BAM signals. 
This allows for a simple identification, from BAM data only, of quiet, and turbulent periods, depending on the number and relevance of perturbations. 

Findings from reductions of the Gaia astrometric and spectro-photometric data on short and long term trends are confirmed by internal diagnostics on the BAM signal, e.g. interferogram frequency distribution (fringe period) and laser source coupling (fringe flux). 

Therefore, the BAM device appears to be a crucial contributor to the preservation of the current astrometric error budget of the Gaia mission, and a potential asset for further improvement in view of the last data release by possible additional exploitation of its diagnostics capabilities. 

\begin{acknowledgements}
This work presents results from the European Space Agency (ESA) space mission {\it Gaia}. {\it Gaia} data are being processed by the {\it Gaia} Data Processing and Analysis Consortium (DPAC). Funding for the DPAC is provided by national institutions, in particular the institutions participating in the {\it Gaia} Multilateral Agreement (MLA). The {\it Gaia} mission website is \url{https://www.cosmos.esa.int/gaia}. The {\it Gaia} archive website is \url{https://archives.esac.esa.int/gaia}. The detailed list of acknowledgements for the {\it Gaia} mission and data processing can be found in \citet{DR4-DPACP-297} and at \url{https://gea.esac.esa.int/archive/documentation/GDR4/Miscellaneous/sec_acknowl}. Instructions for how to acknowledge the use of {\it Gaia} data are given at \url{https://www.cosmos.esa.int/web/gaia-users/credits}.
This work has been funded by ASI under the following contracts to INAF: "Missione GAIA - Partecipazione Italiana al DPAC - fase operativa" - no. 2014-025-R-0 (PI  M. G. Lattanzi) , and "Missione GAIA - Partecipazione Italiana al DPAC – supporto alle attività del Team Scientifico" - no. 2025-10-HH.0 (PI M. G. Lattanzi, R. Drimmel).
Special thanks go to the early contributors to the actual version of AVU/BAM software (from version 17.* on):
Federico Russo, Paolo Giacobbe, Angelo Mulone, Enrico Pigozzi, Marco Pecoraro, Fabio Filippi, Andrea Fonti, Leonardo Tolomei.
We thanks the DPAC publication Board for useful comments during the finalization of this article.

\end{acknowledgements}

\bibliographystyle{aa}
\bibliography{refs} 

\end{document}